\documentclass[aps,pra,onecolumn,11pt,notitlepage,superscriptaddress,
      amsmath,amssymb,longbibliography,nofootinbib]{revtex4-2}
\usepackage[T1]{fontenc}
\usepackage{mathpazo}
\usepackage{amsthm,mathtools,bm,booktabs,microtype}
\usepackage{xcolor}
\definecolor{links}{RGB}{17,65,125}
\usepackage[colorlinks=true,linkcolor=links,citecolor=links,urlcolor=links,
 bookmarksnumbered=true,pdfauthor={Alexander Seidel and Xiang Tang},
 pdftitle={A spectator-oscillator proof of a spectral gap for
the bosonic Moore--Read parent Hamiltonian}]{hyperref}
\allowdisplaybreaks[2]
\newtheorem{theorem}{Theorem}
\newtheorem{lemma}[theorem]{Lemma}
\newtheorem{prop}[theorem]{Proposition}
\newcommand{\C}{\mathbb C}
\newcommand{\dd}{\,\mathrm d}
\newcommand{\Tr}{\operatorname{Tr}}
\newcommand{\Sym}{\operatorname{Sym}}

\newcommand{\ket}[1]{\lvert #1\rangle}
\newcommand{\bra}[1]{\langle #1\rvert}
\newcommand{\norm}[1]{\lVert #1\rVert}
\newcommand{\leg}[2]{\left\langle #1,#2\right\rangle}
\newcommand{\e}{\mathrm e}
\newcommand{\Ran}{\operatorname{Ran}}
\newcommand{\spec}{\operatorname{spec}}
\newcommand{\HH}{\mathcal H}
\newcommand{\KK}{\mathcal K}
\newcommand{\FF}{\mathcal F}
\newcommand{\av}[1]{\langle #1\rangle}
\newcommand{\bH}{\overline H}
\newcommand{\topic}[1]{\medskip\noindent\emph{#1.}\enspace}
\begin{document}

\title{A spectator-oscillator proof of a spectral gap for\texorpdfstring{\\}{}
the bosonic Moore--Read parent Hamiltonian}
\author{Alexander Seidel}
\affiliation{Department of Physics, Washington University in St. Louis,
St. Louis, Missouri 63130, USA}
\author{Xiang Tang}
\affiliation{Department of Mathematics, Washington University in St. Louis,
St. Louis, Missouri 63130, USA}
\date{December 24, 2026}

\begin{abstract}
In this work, we introduce a spectator-oscillator formalism
to study the spectral gap problem for fractional quantum Hall
parent Hamiltonians. Specifically, we apply this formalism
in detail to the parent Hamiltonian of the bosonic Moore--Read
state at filling $\nu=1$. We show how the permutation symmetry
of the many-body wave function can be exploited to establish
a spectral gap without requiring explicit knowledge of the
zero-mode space. In units of the three-particle gap, we
obtain a lower bound of $2/15$ on the plane and on all
sufficiently large spheres, uniformly in particle number.
The proof is computer-assisted. We discuss how a stronger
inequality obtained in the course of the proof may shed
light on the question of screening in the Moore--Read state,
of particular interest in connection with non-Abelian
braiding statistics. We also summarize our results for the
bosonic and fermionic Laughlin parent Hamiltonians, which
originally motivated the development of our formalism.
These include proofs of a spectral gap on the plane and on
the infinite cylinder at arbitrary circumference that can
be checked by hand. Finally, we announce a uniform lower
bound of $1/100$ on the planar gap of the fermionic
Moore--Read parent Hamiltonian at filling $\nu=1/2$.
\end{abstract}
\maketitle

\section{Introduction}\label{intro}

\subsection{The gap problem and the fractional quantum Hall effect}\label{background}

Much of our understanding of the various phases of strongly
correlated quantum systems is based on properties of their low-energy
spectra. These properties govern the low-temperature thermodynamics
and the long-wavelength dynamics of such systems. A basic question is
whether a nonzero energy gap separates the ground state, or
ground-state sector, from the rest of the spectrum in the
thermodynamic limit. The difficulty of answering this question
is well illustrated by the Yang--Mills mass-gap problem~\cite{JaffeWitten2006},
the Haldane gap problem for the spin-one Heisenberg
antiferromagnet~\cite{Haldane1983PLA,Haldane1983PRL,OpenAIHaldane2026,Lu2026},
and the problem of incompressibility of fractional quantum Hall
liquids~\cite{Laughlin1983}. In general the spectral-gap problem is
algorithmically undecidable, even for quantum spin systems with
translation-invariant nearest-neighbor interactions~\cite{CubittEtAl2015,BauschEtAl2020}. In any given
instance, a great deal may thus depend on our ability to identify and
make use of special properties of the Hamiltonian in question.

In the study of topological phases of matter, we are frequently in
the fortunate position of knowing exact ground states of rather
special Hamiltonians. Much of the interest in these Hamiltonians
derives from the expectation that certain properties of their ground
states will persist when the Hamiltonian is changed to one for which
we know no exact eigenstates at all. The usual formulation of this
expectation in terms of adiabatic continuity requires control of a
bulk gap along a path of Hamiltonians~\cite{HastingsWen2005}. Even
the first step, establishing a gap for the model with the known
ground state, can be quite nontrivial. The stability of the gap
under perturbations is a further question, for which important
results are known under additional assumptions on locality and on
the ground-state space~\cite{BravyiHastingsMichalakis2010,MichalakisZwolak2013}.

For the fractional quantum Hall effect, a bulk excitation gap in
the clean system plays a central role in the physical arguments
for the quantization of the Hall
conductance~\cite{laughlin1981,halperin,Laughlin1983}. A particularly
fruitful approach to the study of the incompressible phases of this
system has been to construct interactions for which suitable trial
wave functions are exact zero-energy ground states. The best known
examples are the pseudopotential parent Hamiltonians of the Laughlin
states~\cite{Laughlin1983,Haldane1983,Trugman-Kivelson}. For these
Hamiltonians even the states obtained by introducing an arbitrary
number of quasiholes are known exactly. The fact that all of these
states have energy zero is a useful feature of the models. It allows
one, for example, to study the statistics of quasiholes without first
having to solve for their mutual interaction~\cite{Halperin1984,Arovas1984}.
It also makes the precise formulation of the gap problem important.
The space above which we seek a gap can be quite large.

In this paper we consider the three-body parent Hamiltonian of the
bosonic Moore--Read state at filling factor $\nu=1$. We obtain a
lower bound of $2/15$ on its positive spectrum on the plane, uniformly
in particle number and angular momentum, and on sufficiently large
spheres, uniformly in particle number. Our unit of energy is the
energy of three particles in the interacting channel. We also
establish a strictly positive lower bound common to all spheres,
without determining its numerical value. Our approach, which we call the
\emph{spectator-oscillator formalism}, grew out of work on the two-body parent Hamiltonians of the Laughlin states.
It will be useful to discuss the two problems together. A positive
term that plays an essential part in our proof of the bosonic
Laughlin gap reappears in the Moore--Read problem as part of an
exchange contribution of either sign.

\subsection{The paired state and its zero modes}\label{paired}

For Laughlin quasiholes the statistical part of the phase acquired
in an adiabatic interchange can be studied by following a single
many-body wave function as a function of the quasihole
positions~\cite{Arovas1984}. The possibility of non-Abelian statistics
in the fractional quantum Hall effect~\cite{Wen1991,MooreRead1991}
introduced a qualitatively new aspect into this problem. In the
construction of Moore and Read, several linearly independent states
can be associated with the \emph{same} set of quasihole positions.
Analytic continuation of the conformal blocks representing these
states effects linear transformations which, for different
interchanges, need not commute. It is worth recalling that Moore and
Read~\cite{MooreRead1991} explicitly took incompressibility as a
starting assumption in discussing the physical interpretation of
the conformal blocks. They left the calculation of excitation
energies as a separate dynamical problem.

For even $N$, the polynomial part of the Pfaffian wave function
introduced in this connection is
\begin{equation}\label{pf}
 \Psi^{(q)}(z_1,\ldots,z_N)=
 \operatorname{Pf}\!\left(\frac{1}{z_i-z_j}\right)
 \prod_{i<j}(z_i-z_j)^q .
\end{equation}
We suppress the usual lowest-Landau-level (LLL) Gaussian. The
Pfaffian is the correlation function of the chiral Majorana field
of the Ising conformal field theory. The Jastrow factor comes from
the charge sector. The case $q=2$ describes fermions at half
filling and has been of particular interest in connection with the
even-denominator quantum Hall effect at $\nu=5/2$~\cite{Willett1987,GWW91,GWW92,RH00}.
The case $q=1$ describes bosons and has the same neutral conformal
field theory. We write $\Psi_{\rm MR}=\Psi^{(1)}$.

In the neutral sector an elementary quasihole is represented by
the Ising spin field $\sigma$. The fusion rule
$\sigma\times\sigma=\mathbf 1+\psi_{\rm M}$, with $\psi_{\rm M}$
the Majorana field, allows two intermediate channels for four
quasiholes of total vacuum charge~\cite{MooreRead1991,NW96}.
We shall encounter precisely this multiplicity in counting zero
modes of the parent Hamiltonian.

The Pfaffian in Eq.~\eqref{pf} is also the antisymmetrized product
of $N/2$ identical pair functions. The relation between pairing and
the fractional quantum Hall effect was developed in early work of
Greiter, Wen, and Wilczek~\cite{GWW91,GWW92}, and in studies of
adiabatic continuity and of the edge theory~\cite{GW92,Wen93}.
In the weak-pairing phase of a two-dimensional spinless chiral
$p$-wave superfluid, Read and Green~\cite{RG00} identified precisely
the long-distance behavior $1/z$ of the pair function that occurs
in Eq.~\eqref{pf}. The Majorana zero modes associated with vortices
in the paired system give a particularly direct way of understanding
the non-Abelian transformations under interchange, as demonstrated
by Ivanov~\cite{Ivanov01}. For an approach to pairing and
off-diagonal long-range order starting with the quantum Hall
parent Hamiltonians in second quantization, see
Ref.~\cite{ZhangSchosslerSeidelChen2023}.

For our purposes, the pairing structure is especially useful in
understanding the passage from a two-body to a three-body parent
Hamiltonian. For the bosonic Laughlin state at $\nu=1/2$, the factor
$(z_i-z_j)^2$ excludes relative angular momentum zero for every pair.
In $\Psi_{\rm MR}$, on the other hand, setting two coordinates equal
singles out precisely those terms in which the corresponding particles
are paired. Up to a normalization independent of the coordinates,
\begin{equation}\label{pfpair}
 \Psi_{\rm MR}(\mathbf z,Z,Z)
 =\prod_{i=1}^{N-2}(z_i-Z)^2\,\Psi_{\rm MR}(\mathbf z).
\end{equation}
A third particle now sees a second-order zero at the position
of the pair. Thus the natural contact interaction in this case is
the three-body interaction of Greiter, Wen, and
Wilczek~\cite{GWW92}.\footnote{For spin-polarized fermions the lowest
allowed relative angular momentum of three particles is three.
Read and Rezayi~\cite{ReadRezayi1996} gave the corresponding
projection Hamiltonian and pointed out that the fermionic expression
in Eq.~(3.46) of Ref.~\cite{GWW92} annihilates all antisymmetric
states. The corrected interaction in terms of derivatives of
delta functions is given, e.g., by Rezayi and Haldane~\cite{RH00}.}
It projects each triple onto its state of relative angular momentum
zero, leaving its center of mass (COM) unrestricted. Equivalently, on a
sphere threaded by $F$ flux quanta, it projects three particles
of spin $F/2$ onto total spin $3F/2$~\cite{Haldane1983,ReadRezayi1996}.

Denote this sum of triple projectors on the sphere by $H_{N,F}$.
For even $N$, $\Psi_{\rm MR}$ is its unique zero mode at
$F=N-2$~\cite{ReadRezayi1996,Read2006}. Increasing the flux by $n$ units accommodates $2n$
elementary quasiholes. Nayak and Wilczek~\cite{NW96} exhibited the
two independent four-quasihole states and proposed a spinor
representation of the braid group for $2n$ quasiholes. In their
study of the zero modes of the three-body interaction, Read and
Rezayi~\cite{ReadRezayi1996} gave a particularly instructive
interpretation of this counting. In the presence of quasiholes
one can leave particles unpaired in the Pfaffian construction.
There are $n$ available orbitals for the unpaired fermions of
the neutral sector. For even $N$ their number $b$ must be even.
At fixed generic quasihole positions this gives, for $1\le n\le N$,
\begin{equation}\label{fixedholes}
 \sum_{b\ {\rm even}}\binom nb=2^{n-1}
\end{equation}
independent wave functions. Even for bosons the counting in
Eq.~\eqref{fixedholes} is fermionic, since it takes place in the
antisymmetric factor of Eq.~\eqref{pf}.

Allowing the quasihole positions to vary gives an additional
degeneracy that depends on $b$. For four quasiholes and even
$N$, the counting of Read and
Rezayi~\cite{ReadRezayi1996} gives
\begin{equation}\label{movingholes}
 \dim\ker H_{N,N}=\binom{N/2+4}{4}+\binom{N/2+3}{4}
\end{equation}
zero modes of the $N$-boson Hamiltonian at flux $F=N$.
For a complementary derivation of the corresponding counting
formula on the torus, based on the thin-torus limit, see
Ref.~\cite{SeidelYang2011}.

For the four-quasihole problem the gap we establish separates
\emph{all} the states counted in Eq.~\eqref{movingholes} from the
rest of the spectrum. The Hamiltonian contains no parameters
specifying four quasihole positions. To realize an adiabatic
interchange one would have to select, for each configuration of
positions, a low-energy subspace within this manifold and control
its separation from other states as the positions are varied.
Furthermore, relating the resulting adiabatic
transport~\cite{WilczekZee1984} to the monodromy of conformal blocks
involves information about their inner products~\cite{Read2009,Bonderson2011}.

The example illustrates a rather unusual situation. For more than
three decades it has been possible to address quite detailed questions
about the internal structure of a family of eigenspaces whose dimension
increases rapidly with system size. Much less was known about how
close to these spaces in energy the remaining eigenstates could lie.
Even at $F=N-2$, where only one zero mode remains, the latter problem
has proved difficult.

\subsection{The orbital lattice and the extraction of a cluster}\label{lattice}

There is a further reason why the difficulty of the gap problem for
the quantum Hall parent Hamiltonians may seem surprising. In the
usual second-quantized description of particles confined to a
Landau level~\cite{yoshiokaLee,yoshioka}, the single-particle
orbitals can be regarded as the sites of a one-dimensional lattice.
In particular, the factorized form of the
pseudopotentials~\cite{Marsili,Seidel} brings these problems into
close contact with the theory of frustration-free quantum spin
chains. Each positive term in the Hamiltonian annihilates every
zero mode separately. Moreover, the very conformal field theories
that lead to the wave functions furnish exact matrix product state
(MPS) representations of both the Laughlin and the Moore--Read
states~\cite{Dubail,Zaletel,Estienne}.

The hypotheses under which the MPS construction leads to a gap
for the associated parent Hamiltonian~\cite{FannesNachtergaeleWerner,schuch}
include, in the usual one-dimensional setting, finite bond dimension
and finite interaction range. In the quantum Hall MPSs the auxiliary
space that propagates from one orbital to the next contains
descendants of arbitrarily high level in the conformal field
theory. Furthermore, the number of consecutive orbitals needed
to support an interaction term has no fixed upper bound. Even the question of how the
frustration-free property of the quantum Hall Hamiltonians follows
directly from their infinite-bond-dimension MPS descriptions has
only recently been addressed~\cite{Schossler,Chen}. The argument relies on a recursion in particle number closely
related to that used in Ref.~\cite{Weerasinghe} to derive bounds
on the ground-state energy. An analogous argument applied to an
excited state encounters the difficulty that removing a particle
may leave a substantial component in the zero-mode space of the
smaller system.

The relation to spin chains has been particularly fruitful in
the limit of a thin cylinder or torus. For appropriate truncations
of the fermionic Laughlin interaction, exact MPSs of finite bond
dimension~\cite{Nakamura} and rigorous gap
estimates~\cite{NachtergaeleWarzelYoung,Warzel} are known.
More recently, Lemm, Nachtergaele, Schraven, Warzel, and
Young~\cite{LemmEtAl2026} have established a neutral gap for the
\emph{full} fermionic pseudopotential at $\nu=1/3$ on sufficiently
thin tori.

We describe a different use of the factorization of the interaction.
Consider the contact interaction of $k$ bosons on the plane, with
$k=2$ or 3. In the Bargmann representation the one-particle LLL
is the space $\FF$ of entire functions with measure
$\exp(-|z|^2)\dd^2z/\pi$. Let $a_j$ annihilate a particle in the
normalized orbital $z^j/\sqrt{j!}$. For each set $I$ of $k$ particle labels, let $P_I^{(k)}$
denote the orthogonal projection onto states in which these
particles have zero relative angular momentum, i.e., their
coordinates enter the wave function only through their COM.
With unit coefficient for each such projector, we have on
$\HH_N=\Sym^N\FF$
\begin{align}
 H_N^{(k)}=\sum_{|I|=k}P_I^{(k)}
 &=\sum_{J\ge0} A_{J,k}^\dagger A_{J,k},\label{latticeH}\\
 A_{J,k}
 &=\frac1{\sqrt{k!}}\!
 \sum_{j_1+\cdots+j_k=J}
 \sqrt{\frac{J!}{k^J j_1!\cdots j_k!}}\,
 a_{j_1}\cdots a_{j_k} .\label{latticeA}
\end{align}
Indeed, the square root in Eq.~\eqref{latticeA} is the coefficient
of the corresponding normalized product of orbitals in
\[
 \frac1{\sqrt{J!}}
       \left(\frac{z_1+\cdots+z_k}{\sqrt k}\right)^J .
\]
These are precisely the normalized $k$-particle states having
all their angular momentum in the COM. The sum in
Eq.~\eqref{latticeA} is over ordered orbital indices, including
repetitions. The factor $1/\sqrt{k!}$ makes $A_{J,k}^\dagger$
acting on the vacuum create the above normalized state and gives
$\binom Nk$ choices of the interacting particles in
Eq.~\eqref{latticeH}. The conservation of the sum of the orbital
indices, as well as the absence of a finite interaction range,
is manifest in these expressions.

The factorization in Eq.~\eqref{latticeH} also allows us to
quantify the difficulty in extending the induction in particle
number referenced above from zero modes to the gap problem. To this end, recall
the identity~\cite{Weerasinghe}
\begin{equation}\label{removal}
 \sum_j\leg{a_j\psi}{H_{N-1}^{(k)}a_j\psi}
       =(N-k)\leg{\psi}{H_N^{(k)}\psi},
\end{equation}
valid for $N>k$. Indeed, $a_j$ commutes with $A_{J,k}$, and
summing the occupation numbers in $A_{J,k}\psi$ gives $N-k$.
For normalized $\psi$ orthogonal to all zero modes, the squared
norms of the $a_j\psi$ sum to $N$. Hence, to carry a lower
bound on the gap at particle number $N-1$ over to particle
number $N$ without loss, it would suffice to show that the
squared norms of their projections onto the zero-mode space
of the smaller system sum to at most $k$.

Consider instead the action of the annihilators $A_{J,k}$ themselves.
A zero mode satisfies $A_{J,k}\psi=0$ for every $J$. In estimating the gap we are concerned
with a lower bound on the sum of the squared norms of all
$A_{J,k}\psi$, for $\psi$ orthogonal to the common kernel. It is
then useful to keep track of the COM of the particles that were
annihilated, as a quantum mechanical degree of freedom in its own
right. Thus we consider the wave function
\begin{equation}\label{assemble}
 \sum_{J\ge0}(A_{J,k}\psi)(\mathbf z)\frac{t^J}{\sqrt{J!}}
 =
 \sqrt{\binom Nk}\,
 \psi(\mathbf z,\underbrace{t/\sqrt k,\ldots,t/\sqrt k}_{k}) ,
\end{equation}
where $\mathbf z$ denotes the coordinates of the $N-k$ remaining
particles. The equality follows by expanding $\psi$ in normalized
orbitals. The $k$ annihilations supply a factor $\sqrt{N!/(N-k)!}$,
and the ordered sum on the left evaluates the last $k$ arguments
on the right. The norm squared of Eq.~\eqref{assemble}, including
the norm in $t$, is exactly the expectation value of $H_N^{(k)}$.

We refer to the operation in Eq.~\eqref{assemble} as \emph{cluster
extraction}, to the distinguished cluster as the tagged cluster,
and to the remaining particles as spectators. The latter participate
in the interaction on the same footing as any of the original
particles. In particular, each of them can exchange with a particle
in the tagged cluster. Its motion relative to the COM of that
cluster is described by an oscillator. Since we have retained the
\emph{same} dynamical COM in describing every such relative motion,
these oscillators are mutually nonorthogonal. We shall see how this overlap
limits the combined weight with which different spectators can
occupy the energetically most unfavorable exchange channel.

\subsection{The spectator-oscillator formalism}\label{spectators}

We first developed the spectator-oscillator formalism in 2015
in the course of studying the gap problem for the Laughlin
parent Hamiltonians. At the time, our efforts yielded a number
of nontrivial results for small particle numbers. For example,
we could establish a gap for six bosons on the infinite plane,
uniformly in angular momentum, but our argument failed already
for seven. We hesitated to publish these results in the hope
of extending the method to an analytical proof of a gap uniform
in particle number. More than a decade was to pass before recent
developments, to be discussed in detail in Sec.~\ref{uniform},
enabled us to turn this formalism into the more general tool
for addressing spectral gap problems described here and
in our companion work.

A systematic account
of that work, including its more recent developments, will be given
in a companion paper~\cite{SeidelTangForthcoming}. For reasons
explained below, the application to the three-body interaction is
being presented first. We therefore give a somewhat extended
introduction to the method, beginning with the bosonic Laughlin
problem. Several of the reasons for introducing the spectator
description are most easily appreciated in this example.

\topic{The variational problem}
For $k=2$ the Hamiltonian $H_N^{(2)}$ in Eq.~\eqref{latticeH} is
the Haldane $V_0$ pseudopotential. Its zero modes among symmetric
polynomials are particularly easy to characterize. Vanishing at
$z_i=z_j$ implies divisibility by $(z_i-z_j)^2$ by symmetry, and
hence the zero modes are precisely the multiples of the Laughlin
polynomial by symmetric polynomials. Even in this instance there
is no comparably convenient way of imposing orthogonality to
\emph{all} such multiples as the angular momentum is increased.
In particular, the absence of the Laughlin factor in a polynomial
says very little about its distance from the space of zero modes.

For a positive Hamiltonian $H$ let
$\Delta(H)=\inf(\spec(H)\cap(0,\infty))$. Put
$W_N^{(2)}=(\ker H_N^{(2)})^\perp$ and $n=N-2$. Since every pair
has the same contact probability in a symmetric state, the
variational expression for the gap reads
\begin{align}
 \Delta(H_N^{(2)})
 &=\inf_{\substack{\psi\in W_N^{(2)}\\\norm\psi=1}}
       \leg{\psi}{H_N^{(2)}\psi}
 =\binom N2\inf_{\substack{\psi\in W_N^{(2)}\\\norm\psi=1}}
       \norm{P_{N-1,N}^{(2)}\psi}^2 .\label{variational}
\end{align}
Here and below inner products are linear in the second argument
and $\av{A}_\psi=\leg{\psi}{A\psi}$, without division by the norm.
We refer to the two particles singled out in
Eq.~\eqref{variational} as the \emph{tagged pair}, and to the
remaining $n$ particles as the \emph{spectators}. We denote
the coordinates of the latter by $\mathbf z=(z_1,\ldots,z_n)$
and introduce for the tagged pair the orthonormal coordinates
\[
 t=\frac{z_{N-1}+z_N}{\sqrt2},\qquad
 u=\frac{z_{N-1}-z_N}{\sqrt2}.
\]
The projector $P_{N-1,N}^{(2)}$ retains only the constant term
in the expansion of $\psi$ in powers of $u$. This term is
obtained by setting $u=0$ at fixed $t$. Since the constant
function $1$ has unit norm in the Bargmann space of $u$, we
may simply discard this coordinate when computing the norm
of the projected state.

Absorbing the combinatorial factor in Eq.~\eqref{variational},
we define the pair-extraction map
\begin{align}
 T_N^\dagger:\HH_N&\longrightarrow
       \KK_n=\Sym^n\FF\otimes\FF_t,\nonumber\\
 (T_N^\dagger\psi)(\mathbf z;t)
 &=\sqrt{\binom N2}\,\psi(\mathbf z,t/\sqrt2,t/\sqrt2).
 \label{Tpair}
\end{align}
Here $\FF_t$ is a copy of the one-particle Bargmann space.
By construction,
\[
 \norm{T_N^\dagger\psi}^2
 =\binom N2\norm{P_{N-1,N}^{(2)}\psi}^2
 =\leg{\psi}{H_N^{(2)}\psi}.
\] For the
adjoint operation we restore the vacuum in $u$, transform back
to the original coordinates, and symmetrize over all $N$ particles.
Since $g\in\KK_n$ is already symmetric in the spectators, the
symmetrization amounts to averaging over the choices of the pair.
We thus obtain the reconstruction map
\begin{equation}\label{Trecon}
 (T_N g)(z_1,\ldots,z_N)=
 \frac1{\sqrt{\binom N2}}\sum_{i<j}
 g\!\left(\mathbf z_{\widehat i\,\widehat j};
               \frac{z_i+z_j}{\sqrt2}\right).
\end{equation}
The hats denote omitted arguments. In particular,
\begin{equation}\label{Tproducts}
 H_N^{(2)}=T_NT_N^\dagger,\qquad
 \bH_n^{(2)}=T_N^\dagger T_N .
\end{equation}
The second product is the Gram operator of the reconstructed
states. To see its meaning in the orbital lattice description,
expand $g=\sum_J g_J(\mathbf z)t^J/\sqrt{J!}$. By
Eq.~\eqref{assemble},
\begin{equation}\label{orbitalgram}
 T_N g=\sum_J A_{J,2}^\dagger g_J,\qquad
 (\bH_n^{(2)})_{JJ'}=A_{J,2} A_{J',2}^\dagger .
\end{equation}
The same pair operators that occur contracted over the COM index
in $H_N^{(2)}$ now occur with \emph{two} free COM indices.
In particular the matrix elements between states reconstructed
with different pair angular momenta enter this problem explicitly.

\topic{Zero modes and nullmodes}
It is useful to consider Eqs.~\eqref{Tpair} and~\eqref{Trecon} on
homogeneous polynomials of total degree $L$. An additional
subscript $L$ denotes restriction to this sector of fixed angular
momentum, in which all spaces are finite dimensional. Both extraction and reconstruction preserve the total
angular momentum. By Eq.~\eqref{Tproducts}, a state $\psi$
is a zero mode if and only if $T_N^\dagger\psi=0$, i.e.,
if and only if it is orthogonal to every reconstructed
state $T_Ng$. In finite dimensions it follows that
reconstructing the elements of any basis of $\KK_{n,L}$
gives a spanning set for the orthogonal complement
$W_{N,L}^{(2)}$ of the zero modes. In this sense the orthogonality requirement in
Eq.~\eqref{variational} has been taken care of. There is, however,
considerable freedom in writing a state as a superposition of
reconstructed states. Each linear relation among them gives a
vector $g$ for which the sum in Eq.~\eqref{Trecon} vanishes.
We refer to such a vector as a \emph{nullmode} of the auxiliary
problem. In distinction, a physical \emph{zero mode} is annihilated
by Eq.~\eqref{Tpair}.

For example, in a three-particle reconstruction the coordinate
$z_i-t/\sqrt2$ of the one spectator relative to the pair becomes
$z_i-(z_j+z_k)/2$, where $i,j,k$ are distinct. Summing this
expression over the three choices of $i$ gives zero. This simple
linear relation is present when $L=1$, a sector in which there
is no physical zero mode at all.

On the full plane the two orthogonal decompositions are
\begin{align}
 \HH_N&=W_N^{(2)}\oplus\ker T_N^\dagger,\qquad
 \KK_n=\mathcal W_n^{(2)}\oplus\ker T_N,\nonumber\\
 \mathcal W_n^{(2)}
 &=\overline{\Ran T_N^\dagger}=(\ker T_N)^\perp .
 \label{decomposition}
\end{align}
We call $\mathcal W_n^{(2)}$ the \emph{physical subspace} of the
auxiliary space, or the extraction space. At fixed $L$, every
vector in $W_{N,L}^{(2)}$ has precisely one preimage under $T_N$
in $\mathcal W_{n,L}^{(2)}$. On eigenspaces at energy $E>0$ the
maps $E^{-1/2}T_N$ and $E^{-1/2}T_N^\dagger$ are mutually inverse.
On the full space equality of the nonzero spectra follows from
polar decomposition. Both maps have norm at most $\sqrt{\binom N2}$, by
Eq.~\eqref{Tproducts}. We keep the closure in
Eq.~\eqref{decomposition} until a gap has been proved. A positive
gap then implies that the range is closed.

A lower bound on the spectral gap above the zero-mode space admits
several equivalent formulations.
For $c>0$, each of the following inequalities is equivalent to
$\Delta(H_N^{(2)})\ge c$,
\begin{align}
 H_N^{(2)}\big|_{W_N^{(2)}}&\succeq cI,
 & (H_N^{(2)})^2&\succeq cH_N^{(2)},\label{twochoices}\\
 \bH_n^{(2)}\big|_{\mathcal W_n^{(2)}}&\succeq cI,
 & (\bH_n^{(2)})^2&\succeq c\bH_n^{(2)}.\label{auxtwochoices}
\end{align}
The first inequality in Eq.~\eqref{twochoices} involves the
orthogonality condition discussed above. The second applies on the
full physical Hilbert space, at the expense of introducing terms
involving up to four particles~\cite{Knabe1988}. For a three-body
Hamiltonian this number increases to six.

At first sight, the same difficulties remain.
In particular, passing to the first inequality in
Eq.~\eqref{auxtwochoices} has replaced one orthogonality
requirement by another. There is, however, a considerable
difference in the information available to us about the two
subspaces. To conclude that $g$ belongs to $\mathcal W_{n,L}^{(2)}$,
it suffices to know that
\[
                 g=T_N^\dagger\psi
\]
for \emph{some} homogeneous symmetric polynomial $\psi$ of
degree $L$. There
is no orthogonality condition on $\psi$. Membership in $\mathcal W_{n,L}^{(2)}$ is effectively
determined by the original Bose symmetry of the $N$
particles. In the auxiliary space, however, much of this
symmetry is hidden. Only the symmetry among the $n$
spectators is manifest in $g$. Indeed, exchanging a spectator
with a member of the tagged pair generally takes us off the
coincidence manifold $z_{N-1}=z_N$ on which $g$ specifies
the original wave function. If we impose only the manifest
spectator symmetry, we admit nonphysical states that in
general contain nullmode components. It is thus by no means
obvious how to test a given spectator wave function $g$
for the hidden symmetry required of a physical state.

Fortunately, for the purpose of establishing a lower bound
on the gap, we need no complete test of this kind. Even a
single necessary condition imposed on $g$ by the hidden
Bose symmetry can be put to good use. Any
bounded self-adjoint operator that annihilates the extraction
space can be added to
the Gram operator without affecting the first inequality in
Eq.~\eqref{auxtwochoices}. In particular, we may change the
operator on its null space with the aim of proving a lower bound on
the \emph{whole} auxiliary space. A useful choice can at once
eliminate a troublesome term in the Gram operator and simplify
the interactions that remain. We illustrate both possibilities.

\topic{The relative oscillators and hidden permutation symmetry}
Consider the effect of inserting Eq.~\eqref{Trecon} into
Eq.~\eqref{Tpair}. Reconstructing the original pair gives the
identity. Pairing a spectator $i$ with either of the tagged
particles gives the substitution
\begin{equation}\label{pairsub}
 (z_i,t)\longmapsto
   \left(\frac t{\sqrt2},\frac{z_i}{\sqrt2}+\frac t2\right).
\end{equation}
It preserves the normalized three-particle COM $Z_i$ and sends
$r_i$ to $-r_i/2$, where
\begin{equation}\label{relpair}
 Z_i=\frac{z_i+\sqrt2t}{\sqrt3},\qquad
 r_i=\frac{\sqrt2z_i-t}{\sqrt3}.
\end{equation}
Consequently the exchange is diagonal in the occupation of the
$r_i$ oscillator, with eigenvalues $(-1/2)^q$, $q=0,1,\ldots$.
The creation and annihilation operators and their commutators are
\begin{align}
 c_i^\dagger&=r_i,\quad c_i=\frac{\sqrt2\,\partial_{z_i}-\partial_t}{\sqrt3},
 & [c_i,c_j^\dagger]&=\frac23\delta_{ij}+\frac13,\nonumber\\
 N_{r_i}&=c_i^\dagger c_i,
 & [N_{r_i},N_{r_j}]&=\frac13(c_i^\dagger c_j-c_j^\dagger c_i)
 \quad (i\ne j).\label{commutator}
\end{align}
We identify a coordinate with the operator of multiplication by
that coordinate. The $n$ modes $r_i$ are linearly independent and
orthogonal to the overall COM
$(\sum_i z_i+\sqrt2t)/\sqrt{n+2}$. They thus account for all the
relative degrees of freedom. In employing them as coordinates we
must keep the inherited Bargmann inner product. Treating them as
independent canonical oscillators would, in particular, change
the commutator in Eq.~\eqref{commutator}.

The most negative exchange eigenvalue is $-1/2$. Its coefficient
in a physical amplitude vanishes identically. With $Z_i$ held
fixed, the term linear in $r_i$ in $g=T_N^\dagger\psi$ is
proportional to the value of
\[
  (2\partial_{z_i}-\partial_{z_{N-1}}-\partial_{z_N})\psi
\]
at coincidence of the three particles. The three derivatives
are equal there by Bose symmetry. Writing
$E_{i,q}=\mathbf 1_{\{q\}}(N_{r_i})$ we thus have
\begin{equation}\label{onezero}
 E_{i,1}g=0\qquad (i=1,\ldots,n).
\end{equation}
In the three-particle example above, this is precisely
orthogonality to the linear relation among the reconstructed
states. In general, all $n$ conditions in Eq.~\eqref{onezero}
must hold simultaneously, although the $n$ occupation numbers
do not commute.

The remaining terms in the reconstruction sum use two spectators
$i,j$. Write $x_{ij}=(z_i+z_j)/\sqrt2$ and
$u_{ij}=(z_i-z_j)/\sqrt2$. The substitution now reads
\[
 (u_{ij},x_{ij},t)\longmapsto(0,t,x_{ij}).
\]
It is the product of two commuting operators, the contact projector
$P_{ij}^{(2)}$ and the interchange $\mathsf R_{ij}$ of $x_{ij}$
and $t$. We have thus obtained, on $\KK_n$,
\begin{equation}\label{pairgram}
 \bH_n^{(2)}=I+2\sum_i(-1/2)^{N_{r_i}}
                   +\sum_{i<j}P_{ij}^{(2)}\mathsf R_{ij}.
\end{equation}
Individual labeled terms act on the ambient tensor product.
Only their permutation-invariant sums need preserve spectator
symmetry. For an extracted amplitude the last substitution
interchanges two coincident pairs in $\psi$. Consequently
\begin{equation}\label{pairtwozero}
 P_{ij}^{(2)}\mathsf R_{ij}g=P_{ij}^{(2)}g,\qquad
 g\in\mathcal W_n^{(2)} .
\end{equation}
The contact projection is important here. There is in general
no symmetry interchanging the COM of an arbitrary spectator
pair with that of the tagged pair. Both
Eqs.~\eqref{onezero} and~\eqref{pairtwozero} extend from
extracted polynomials to the entire extraction space by
continuity.

With $V_n^{(2)}=\sum_{i<j}P_{ij}^{(2)}$, the auxiliary
Hamiltonian on its physical subspace therefore takes the form
\begin{equation}\label{pairphysical}
 \bH_n^{(2)}g=
 \left[I+2\sum_i(-1/2)^{N_{r_i}}+V_n^{(2)}\right]g,\qquad
 g\in\mathcal W_n^{(2)}.
\end{equation}
The original interaction among the spectators has reappeared
with its original coefficient. In particular, no term in the
brackets now acts on more than two auxiliary coordinates.
The four-particle terms of the square in
Eq.~\eqref{twochoices} have become a two-particle interaction in
Eq.~\eqref{pairphysical}.

\topic{Positive completions}
Consider the two positive operators
\[
 S_1^{(2)}=\sum_i E_{i,1},\qquad
 Q_n=\sum_{i<j}P_{ij}^{(2)}(I-\mathsf R_{ij}).
\]
Positivity of $Q_n$ follows from commutation of each projector
with the corresponding reflection. For $a\ge0$ we can form the
positive completion
\begin{align}
 G_n(a,1)&=\bH_n^{(2)}+a S_1^{(2)}+Q_n\nonumber\\
 &=I+\sum_i\left[2(-1/2)^{N_{r_i}}+aE_{i,1}\right]+V_n^{(2)}
       \qquad\text{on }\KK_n .\label{completion}
\end{align}
For $a=1$ this prescription cancels the occupation-one term
altogether. It also replaces an exchange of indefinite sign by
the positive interaction $V_n^{(2)}$. On the extraction space,
neither change has any effect.

Here the implication of a whole-space bound goes somewhat further
than establishing a gap. Suppose $G_n(a,1)\succeq cI$ on $\KK_n$
for some $c>0$, and suppose $g$ satisfies both
Eqs.~\eqref{onezero} and~\eqref{pairtwozero}. Decompose $g$ as in
Eq.~\eqref{decomposition}. Its component in $\mathcal W_n^{(2)}$
satisfies both conditions, so its component in $\ker T_N$ does also.
The latter is then annihilated by each of the three terms in the
first line of Eq.~\eqref{completion} and must vanish. Hence
\begin{equation}\label{pairimage}
 \mathcal W_n^{(2)}=\ker S_1^{(2)}\cap\ker Q_n .
\end{equation}
Such a strictly positive bound does hold, uniformly in $n$, as
discussed below. Thus in this problem the gap proof also solves
the extension problem posed by Eq.~\eqref{Tpair}. The two simple
conditions resulting from the hidden permutation symmetry are
sufficient. For applications to other interactions it is useful
to keep in mind that the argument for a lower bound on the physical
subspace requires only necessity.

\subsection{Finite-particle bounds on the infinite plane}\label{finite}

One of the features that originally attracted us to the
spectator-oscillator formalism was the ease with which it
allowed us to obtain nontrivial lower bounds on the gap for
small particle numbers. For example, a rather elementary
argument gives
\begin{equation}\label{recursion}
 \Delta(H_6^{(2)})\ge\frac3{20}.
\end{equation}
We emphasize that even at fixed particle number the problem
on the plane is infinite-dimensional, and that this bound holds
at arbitrarily large angular momentum. The argument, which
dispenses altogether with the interaction among the spectators,
will be given in our forthcoming paper~\cite{SeidelTangForthcoming}.
Our attempts at extending these results to a uniform bound
in particle number, however, were unsuccessful.

\subsection{Uniform bounds for the Laughlin Hamiltonians}\label{uniform}

The situation changed with the recent breakthroughs on the
Laughlin gap problem. Two developments were of particular interest
to us. In the first, Scheer and Khalaf~\cite{ScheerKhalaf2026}
showed how to obtain a hierarchy of lower bounds on the gap of
the fermionic $V_1$ pseudopotential by semidefinite programming
(SDP). An important feature of this approach is that a calculation
on a \emph{fixed} number of orbitals can give a lower bound for
arbitrarily large systems. The orbitals enter in the construction
of positive operators to be compared with the square of the
Hamiltonian. The error due to the restriction to finitely many
orbitals in this comparison is bounded analytically. Exact
certification of a finite SDP, together with control of the rank of the
affine constraint matrix
in the limit of vanishing inverse flux, gave a thermodynamic
lower bound greater than $1/100$.

The second development was a proof of the fermionic Laughlin gap
obtained with the help of artificial intelligence (AI) and released
by OpenAI~\cite{OpenAI2026}. Here a Fock-space inequality of the
form $H^2\succeq\gamma H$ holds on all sufficiently large
spheres, for any fixed $0<\gamma<0.04616733319001$, independently
of the particle number. In particular this gives $1/25$ at
Laughlin filling. The unperturbed inequality has also been
formalized in Lean~\cite{OpenAILean}. A separate work addresses
stability at Laughlin flux under sufficiently weak bounded scalar
one-body potentials projected to the LLL~\cite{OpenAIStability2026}.
The two approaches to the gap problem were developed independently.
As described in the Note Added to Ref.~\cite{ScheerKhalaf2026},
Scheer and Khalaf had obtained a rational certificate at zero
inverse flux and were completing the rank-stability analysis when
the OpenAI manuscripts became public on October~6, 2026.

The two developments proved highly complementary. In the
OpenAI argument one has considerable freedom in choosing the
auxiliary operators entering a sum of squares. Gao~\cite{Gao2026}
used AI-assisted analysis and an SDP search over such operators
to increase the lower bound to $0.21900378\ldots$ on the plane,
with every strictly smaller bound valid on sufficiently large
spheres. For the bosonic $V_0$ pseudopotential, Shen~\cite{Shen2026}
has made available an AI-generated candidate proof of a lower
bound of $1/3$ for spherical flux $F\ge3088$, together with
a planar limit at fixed particle number and degree.

The work of Scheer and Khalaf and the AI-assisted developments
just described prompted us to return to the spectator-oscillator
formalism. The freedom to choose auxiliary operators in these
calculations has a natural counterpart in the spectator space,
extending well beyond the cancellation of a forbidden channel
in Eq.~\eqref{completion}. We were now
in a position to combine the analytical simplifications afforded
by the oscillator description with semidefinite programming
and AI-assisted mathematical research. We describe some of the
results here, since both the possibilities and the limitations
of this approach to the two-body problem are quite relevant
to what follows. The proofs and verification materials have been made publicly
available in our
\href{https://github.com/aseidelusa/laughlin-spectator-formalism}{research repository}
and in six successive releases archived between December~2
and~17, 2026~\cite{SeidelTangLaughlin02Draft,
SeidelTangLaughlin03Draft,SeidelTangLaughlin04Draft,
SeidelTangLaughlin05Draft,SeidelTangLaughlin06Draft,
SeidelTangSpectatorArchive2026}.
The forthcoming paper~\cite{SeidelTangForthcoming} will give a
systematic treatment.

\topic{The role of the spectator interaction}
Consider again Eq.~\eqref{completion}. Let $\nu_\alpha$ count
the spectators in a normalized coherent orbital
$\phi_\alpha(z)=\exp(\alpha z-|\alpha|^2/2)$. Any two particles
in this orbital are in the relative vacuum, since their product
wave function depends only on the sum of their coordinates.
Consequently, on the full spectator space,
\begin{equation}\label{paircost}
 \nu_\alpha\preceq I+\binom{\nu_\alpha}2\preceq I+V_n^{(2)} .
\end{equation}
The first inequality follows from $m\le1+\binom m2$ for integral
$m\ge0$. The important point is that the right side is independent
of both $\alpha$ and, in its coefficients, $n$.

To relate Eq.~\eqref{paircost} to the relative oscillators, one
can test the tag at the same position. Write $\rho_{p,\alpha}$
for the projector onto the $p$th oscillator state of the tag
displaced by $\sqrt2\alpha$. Tensor Eq.~\eqref{paircost} with this
projector and integrate with measure $2\dd^2\alpha/\pi$.
The tag projectors resolve the identity with this measure. For
a given spectator, the joint displacement is entirely in $Z_i$
of Eq.~\eqref{relpair}, by $\sqrt3\alpha$. The original $p$
quanta in $t$ distribute between $Z_i$ and $r_i$ with weights
$2/3$ and $1/3$, respectively. Integrating out $Z_i$ therefore
gives~\cite{SeidelTangLaughlin02Draft}
\begin{equation}\label{relativeoccupation}
 \sum_{q=0}^p b_{p,q}\sum_i E_{i,q}\preceq I+V_n^{(2)},
 \qquad
 \sum_q b_{p,q}s^q=\frac23\left(\frac{2+s}{3}\right)^p .
\end{equation}
The prefactor $2/3$ is the ratio of the two displacement
Jacobians. This is an estimate on simultaneous occupation
weights of the overlapping oscillators, obtained by counting
particles in a single ordinary one-particle orbital.

Another set of inequalities involving the \emph{same} sums
$\sum_i E_{i,q}$ is obtained by restoring the extracted pair
with relative wave function $u^j/\sqrt{j!}$ and symmetrizing
one of its members with the spectators. A squared norm results
for every $j$, even or odd. Symmetrizing both members at this
stage would give zero for every odd $j$. Suitable positive
linear combinations of these inequalities and
Eq.~\eqref{relativeoccupation} allow us to estimate the entire
exchange sum, leaving part of the spectator interaction unused.
One particularly simple choice gives~\cite{SeidelTangLaughlin02Draft,SeidelTangSpectatorArchive2026}
\begin{equation}\label{laughlinreserve}
 G_n(4/3,1)\succeq \frac3{250}I+\frac{369}{500}V_n^{(2)} .
\end{equation}
In particular this proves the strict positivity on all of $\KK_n$
needed for Eq.~\eqref{pairimage}. The $3/250$ here may seem modest compared with $3/20$ in
Eq.~\eqref{recursion}. It applies, however, with \emph{arbitrarily
many} spectators. Moreover, unlike the proof of the latter
estimate, the proof of Eq.~\eqref{laughlinreserve} makes use of
$V_n^{(2)}$ even though most of this operator is still present
on the right.

A second choice gives the hand-checkable planar gap bound
$86493971/1025024000=0.0843823861\ldots>1/12$. Both estimates
also give lower bounds in the large-flux limit on the sphere.
On the whole planar auxiliary space one obtains, in particular,
$G_n(1,1)\succeq c_0 I$ with $c_0>1/16$.

In the fermionic $V_1$ problem one
extracts a pair of relative angular momentum one. Antisymmetry
then imposes constraints on four-particle amplitudes that make
it possible to reduce the requisite positivity checks to small
matrices. Two hand-checkable planar arguments, using the magnetic translation averages
of the squares of two and seven local fields, respectively,
give bounds greater than $1/94$ and
$1/50$~\cite{SeidelTangLaughlin03Draft}. One of the seven fields, for example,
creates particles in orbitals zero and one after pair extraction.
We shall make frequent use of such insertions below. The two constructions can retain,
respectively, $1/14$ and $3/20$ of the interaction among
the spectators on physical amplitudes.
Thus the original aim of
a proof by hand could be realized for both statistics.

\topic{Bounds on the physical subspace}
An estimate on the full auxiliary space, while convenient for
analytical purposes, may be unnecessarily restrictive in searching
for a large lower bound. An inequality that fails on arbitrary
spectator amplitudes can still hold on the image of extraction.
For bosons, an initial computer-assisted calculation gave a
planar bound of $0.2739296$~\cite{SeidelTangLaughlin02Draft}.
Using two Gram matrices to test physical amplitudes, we obtain
a lower bound of $0.53475190778995\ldots$ on the full
plane~\cite{SeidelTangLaughlin04Draft}. In the normalization of
Eq.~\eqref{latticeH}, more than half of the two-particle gap thus
survives at arbitrary particle number. The spherical bound also
exceeds $1/2$ for $F\ge10^4$, and the full planar coefficient is
recovered for $F\ge10^8$~\cite{SeidelTangLaughlin05Draft}.

For fermions, a calculation with ten active orbitals gives
$0.20039$. Increasing this number to eleven gives
$0.24165618\ldots$, improving on the bound of
Ref.~\cite{Gao2026}. The active orbitals enter the finite
verification of a local inequality restricted to the allowed
four-particle amplitudes.
The resulting bounds apply to the untruncated planar interaction
for all $N\ge2$ and all allowed angular momenta, and any strictly
smaller constants apply on sufficiently large
spheres~\cite{SeidelTangLaughlin02Draft,SeidelTangSpectatorArchive2026}.
The proof of these stronger estimates includes exact computer
verification of the finite matrices. They are independent of
the separate compact rational treatment of the fermionic problem
in the archive, for which review of the matrix calculation is
still incomplete.

An application of our improved fermionic gap bound to
fractional Chern insulators is worth pointing out.
Liu and Zhu~\cite{LiuZhu2026} have derived a gap criterion
for Laughlin parent Hamiltonians in a class of vortexable
Chern bands. Their argument involves particle loss and thus
requires a gap estimate valid for all particle numbers.
In Eq.~(9) of Ref.~\cite{LiuZhu2026}, we may therefore
substitute our lower bound of $6/25$ for the value $1/5$
used in their examples, enlarging the range of deformations
for which a positive gap can be established. For related
recent results on ideal Chern bands on the torus,
see Ref.~\cite{PhongLewandowski2026}.

\topic{Changing the geometry}
The infinite cylinder poses a somewhat different problem. As the
circumference is reduced, even the two-particle gap of the physical
interaction tends to zero. It is thus natural to ask what fraction
of the two-particle gap at the \emph{same} circumference can be
retained uniformly in particle number. For the full interaction on
the infinite orbital lattice, the answer is at least $1/1000$ for
bosons and $1/100$ for fermions, at every positive circumference,
every finite $N\ge2$ and every total
momentum~\cite{SeidelTangLaughlin06Draft}. The bosonic estimate
can be checked by hand. The fermionic estimate is computer-assisted.
We also obtain an independent hand-checkable fermionic result
with a much smaller positive uniform coefficient~\cite{SeidelTangSpectatorArchive2026}.
In the latter argument, the cubic coincidence zero of fermionic
Laughlin zero modes permits a transport of annihilation constraints
in the orbital lattice. An estimate on angles between the resulting
subspaces extends the argument into a range of circumferences
overlapping that covered by the analysis near the planar limit.
In particular, the cylinder results include arbitrarily wide
cylinders. For fermions the full eleven-orbital planar coefficient
is retained already for $\kappa=\ell_B/R\le0.357$, where $R$
is the cylinder radius and $\ell_B$ the magnetic length~\cite{SeidelTangSpectatorArchive2026}.
The torus result of Ref.~\cite{LemmEtAl2026} concerns a system
periodic in both directions at sufficiently small circumference.
For flat tori with sufficiently large shortest period,
gap estimates have been reported by Hou~\cite{Hou2026}
and Gu~\cite{Gu2026}. The latter work also addresses the
fermionic problem on the infinite cylinder.

While completing this manuscript, we became aware of a
remarkable development due to Goel~\cite{Goel2026Surfaces},
who reports an extension of the approach of
Ref.~\cite{OpenAI2026} to smooth closed oriented surfaces
of arbitrary fixed genus. A lower bound of $1/25$ on the
positive spectrum of the fermionic $V_1$ Hamiltonian is
obtained, uniformly in particle number, upon sufficiently
large dilation of the surface at fixed magnetic length.

\subsection{From the Laughlin to the Moore--Read Hamiltonian}\label{extraction}

In view of these results, it was natural to ask to what extent
the method depended on the two-body character of the interaction.
The Moore--Read Hamiltonians seemed to us particularly interesting
in this regard. Among other things, the construction of the
zero modes in terms of pairs might suggest that much of the
analysis of the two-body problem could be carried over. In the
spectator description one encounters a difficulty related quite
directly to the fact that the particles \emph{can} form pairs.

Our original intention was to introduce the spectator-oscillator
formalism in our paper on the Laughlin problem, and subsequently
to discuss the bosonic and fermionic Moore--Read Hamiltonians
together. The fermionic problem proved considerably more
difficult, and we were still working on it when an independent
proof of a gap for the bosonic Hamiltonian appeared in the work
of Arhan Canli~\cite{Canli2026}. The appearance of this work on
December~22, 2026, prompted us to make our bosonic results
available separately and to reverse the intended order of
presentation. Our two research drafts, dated December~12 and 13,
were released together on
December~23~\cite{SeidelTangMRFirst2026,SeidelTangMRTwoChannels2026,SeidelTangMRArchive2026}.
We give a comparison with Ref.~\cite{Canli2026} below, once we
have introduced the relevant operators.

As it turned out, we did not have to wait much longer for
the fermionic result. We have since obtained a uniform spectral
gap for the fermionic Moore--Read parent Hamiltonian on the
plane as well. Specifically, denoting by $H_N^{\rm f}$ the sum
over unordered triples of the orthogonal projectors onto
relative angular momentum three, we obtain
\[
 \inf_{N\ge3}\Delta(H_N^{\rm f})>\frac1{100}.
\]
This result applies to the full planar Hilbert space, without
restriction on angular momentum. Proof notes, certificate data,
and verification programs are available in
Ref.~\cite{SeidelTangFermionicMR}. We will present the
computer-assisted proof in a separate paper.

\topic{Triple extraction}
Returning to the bosonic problem, we henceforth write
$H_N=H_N^{(3)}$, $P_A=P_A^{(3)}$ for a triple $A$, and
$W_N=(\ker H_N)^\perp$. We write $M=N-3$ for the number of
spectators and $C_N=\binom N3$ for the number of triples.
As in Eq.~\eqref{variational},
\begin{equation}\label{mark}
 \Delta(H_N)=C_N\!\!\inf_{\substack{\psi\in W_N\\\norm\psi=1}}
 \norm{P_{\{N-2,N-1,N\}}\psi}^2 .
\end{equation}
Call the last three coordinates $x,y,z$ and put
\begin{equation}\label{triplecoords}
 t=\frac{x+y+z}{\sqrt3},\qquad
 u=\frac{x-y}{\sqrt2},\qquad
 \xi=\frac{x+y-2z}{\sqrt6}.
\end{equation}
Putting the triple in contact projects both relative oscillators
$u,\xi$ onto their vacuum. The extraction and reconstruction
maps of Eqs.~\eqref{Tpair} and~\eqref{Trecon} become
\begin{align}
 B_N&:\HH_N\longrightarrow\KK_M=\Sym^M\FF\otimes\FF_t,\nonumber\\
 f(\mathbf z;t)=(B_N\psi)(\mathbf z;t)
 &=\sqrt{C_N}\,\psi(\mathbf z,t/\sqrt3,t/\sqrt3,t/\sqrt3),
 \label{extractionmap}\\
 (B_N^\dagger g)(z_1,\ldots,z_N)
 &=\frac1{\sqrt{C_N}}\sum_{|A|=3}
 g\!\left(\mathbf z_{\widehat A};\frac{\sum_{a\in A}z_a}{\sqrt3}\right).
 \label{reconstruct}
\end{align}
Thus $B_N$ plays the role of $T_N^\dagger$ in the pair problem.
We have
\begin{equation}\label{gramdef}
 H_N=B_N^\dagger B_N,\qquad \bH=B_N B_N^\dagger,\qquad
 \mathcal W_M=\overline{\Ran B_N}=(\ker B_N^\dagger)^\perp .
\end{equation}
The correspondence of positive spectra and the distinction between
zero modes and nullmodes are unchanged.

\topic{Exchanges with the tagged triple}
In $\bH$ hold the extracted triple fixed. The triple $A$ in
Eq.~\eqref{reconstruct} can contain $b=0,1,2,3$ spectators,
in $\binom3b\binom Mb$ ways. The four multiplicities add up
to $C_N$, the eigenvalue on the constant polynomial.
The term $b=0$ is the identity. For one incoming spectator the
analogue of Eq.~\eqref{pairsub} is
\[
 (z_i,t)\longmapsto
       \left(\frac t{\sqrt3},\frac{z_i}{\sqrt3}+\frac{2t}{3}\right).
\]
We now use $Z_i,r_i$ for the normalized four-particle COM and
the orthogonal relative mode. The substitution leaves $Z_i$
unchanged and multiplies $r_i$ by $-1/3$, so that
\begin{equation}\label{gamma}
 Z_i=\frac{z_i+\sqrt3t}{2},\qquad
 r_i=\frac{\sqrt3 z_i-t}{2},\qquad
 \Gamma_i=(-1/3)^{N_{r_i}} .
\end{equation}
The relative oscillators now have overlap $1/4$,
$[c_i,c_j^\dagger]=(3\delta_{ij}+1)/4$ for
$c_i=(\sqrt3\partial_{z_i}-\partial_t)/2$.
As for the pair, occupation one is forbidden by Bose symmetry,
now at four-particle coincidence. We make use of the precise
form of this restriction in Sec.~\ref{constraints}.

For $N=4$ this already solves the problem. Removing the overall
COM leaves the monomials $r_1^q/\sqrt{q!}$, with Gram eigenvalues
\begin{equation}\label{four}
 \varepsilon_q=1+3(-1/3)^q,\qquad
 \Delta(H_4)=\varepsilon_3=\frac89 .
\end{equation}
For $q\ne1$ the normalized physical eigenfunctions are
\begin{equation}\label{fourpsi}
 \Psi_q=\frac1{\sqrt{\varepsilon_q}}B_4^\dagger
                    \frac{r_1^q}{\sqrt{q!}}
 =\frac{(2/\sqrt3)^q}{2\sqrt{\varepsilon_q q!}}
   \sum_{i=1}^4(z_i-z_{\rm c})^q,\qquad
 z_{\rm c}=\frac14\sum_{i=1}^4 z_i .
\end{equation}
The sum vanishes identically at $q=1$, as it must for a nullmode.
Multiplying the states in Eq.~\eqref{fourpsi} by normalized
powers of the total COM coordinate gives a basis of positive-energy
eigenstates. The spectrum also contains the limit point $1$.

The first new feature occurs for five particles. When two
spectators $i,j$ enter $A$, both of their arguments in $g$
are replaced by $t/\sqrt3$, while the new tag contains one
original member of the triple. In terms of the same $x_{ij}$ and
$u_{ij}$ used in the pair problem, we obtain
\begin{equation}\label{pairchange}
 u_{ij}\mapsto0,\qquad
 \begin{pmatrix}x_{ij}\\ t\end{pmatrix}\longmapsto
 \begin{pmatrix}0&\sqrt{2/3}\\ \sqrt{2/3}&1/3\end{pmatrix}
 \begin{pmatrix}x_{ij}\\ t\end{pmatrix}.
\end{equation}
The normalized five-particle COM
$(\sqrt2 x_{ij}+\sqrt3 t)/\sqrt5$ is unchanged, while
\begin{equation}\label{pairmode}
 w_{ij}=\frac{\sqrt3 x_{ij}-\sqrt2 t}{\sqrt5}
             \longmapsto-\frac23 w_{ij}.
\end{equation}
The projection onto the $u_{ij}$ vacuum commutes with the number
operator of the $w_{ij}$ mode. The resulting exchange is therefore
$P_{ij}^{(2)}(-2/3)^{N_{w_{ij}}}$, with three choices for the
member of the original triple that remains.

Finally, a triple $A$ of spectators gives $P_A\mathsf R_A$,
where $\mathsf R_A$ interchanges its COM with $t$ and leaves its
two internal coordinates unchanged. Collecting the four terms we
obtain on the full auxiliary space
\begin{equation}\label{raw}
 \bH=I+3\sum_i\Gamma_i+
       3\sum_{i<j}P_{ij}^{(2)}(-2/3)^{N_{w_{ij}}}
        +\sum_{|A|=3}P_A\mathsf R_A .
\end{equation}
All the sums are over spectators. In the last term only, there
are two disjoint clusters of the same size. On putting both in
contact, interchanging their positions in the original wave
function has no effect. Hence $P_A\mathsf R_A f=P_A f$ for
$f\in\mathcal W_M$. We write $V=V_M=\sum_{|A|=3}P_A$ for the
interaction among the spectators, with $V=0$ if $M<3$.

\topic{The role of the two-body contact}
It is instructive to put the resulting expressions side by side.
With the appropriate relative oscillator for each tag,
Eqs.~\eqref{pairphysical} and~\eqref{raw} give
\begin{align}
 \bH_n^{(2)}g
 &=\left[I+2\sum_i(-1/2)^{N_{r_i}}
               +\sum_{i<j}P_{ij}^{(2)}\right]g,
 &&g\in\mathcal W_n^{(2)},\nonumber\\
 \bH f
 &=\left[I+3\sum_i(-1/3)^{N_{r_i}}
     +3\sum_{i<j}P_{ij}^{(2)}(-2/3)^{N_{w_{ij}}}+V_M\right]f,
 &&f\in\mathcal W_M .\label{sidebyside}
\end{align}
The one-spectator exchange has, if anything, become more favorable.
After excluding occupation one its lowest contribution per
spectator has changed from $-1/4$ to $-1/9$. More importantly,
the very projector $P_{ij}^{(2)}$ that made it possible to
control the occupations in Eq.~\eqref{paircost} now occurs
multiplied by an exchange of indefinite sign. Symmetry of the
two spectators requires their occupation of $u_{ij}$ to be
even. It puts no such parity restriction on $w_{ij}$, the
motion of their COM relative to the triple. In particular, a
pair in contact may contribute \emph{negatively} to the energy
in the second line of Eq.~\eqref{sidebyside}.

The distinction is already apparent upon trying to reproduce
Eq.~\eqref{paircost}. For the three-body interaction the analogous
inequality is $\nu_\alpha\preceq 2I+V_M$. Two spectators may
occupy the same coherent orbital at no cost in $V_M$. In fact,
already for two spectators $V_M=0$, while $P_{12}^{(2)}$ has
eigenvalue one on a whole family of states. There can thus be
no bound on the pair contact by a multiple of $V_M$ alone.
Moreover, the magnitude of the pair exchange at relative degree
$q$ decays as $(2/3)^q$, compared to $(1/3)^q$ for a single
exchange, and the number of pairs grows quadratically with $M$.
Even an accurate estimate on the most unfavorable state of a
single pair can be of little use after multiplication by
$\binom M2$.

It is useful at this point to retain the state of a
pair \emph{before} putting it in contact. At fixed relative
degree there are several ways of distributing that degree between
$u_{ij}$ and $w_{ij}$. The absence of the linear term in $r_i$
relates the component with $u_{ij}$ in its vacuum to the other
components. At degree three this restricts the fraction of the
pair weight in the vacuum to at most $1/28$. At degree five, this
restriction alone allows a fraction
$2683/3088$, or nearly $87\%$ [Eq.~\eqref{fiveprice}]. It then matters whether a state of the
pair with a large vacuum component can occur with appreciable
weight for many different pairs sharing a spectator. For example,
removing two spectators and returning one gives an amplitude
with the same number of particles as removing just one spectator.
Their overlap probes the pair. In the squared norm of the former
amplitude the returned particle can exchange with a third
spectator. Positivity of the Gram matrix of the two amplitudes
therefore relates the pair contribution to a three-spectator
density, on which the interaction $V_M$ imposes restrictions.
Equation~\eqref{exampleminor} gives an explicit instance of this
comparison.

Quite generally, in a $k$-body contact problem the terms with
$b$ incoming spectators, $0<b<k$, project their $b-1$ internal
modes onto the vacuum. With $x$ their normalized COM, the
substitution on $(x,t)$ has off-diagonal entries $\sqrt{b/k}$
and diagonal entries $0,1-b/k$. It fixes the joint COM, so its
other eigenvalue is $-b/k$. Only for $b=k$ can we again use
interchange of identical clusters to obtain the positive
interaction on the spectators. The three-body problem is the
first member of this sequence in which an exchange involves the
internal state of more than one incoming spectator. We do not
assume that the conditions used to estimate these exchanges
characterize the full extraction space for the three-body problem.

\topic{The interaction among the spectators}
For a gap estimate it would suffice to bound the second line of
Eq.~\eqref{sidebyside} from below, in expectation value, by
$c\norm f^2$ with $c>0$. As in Eq.~\eqref{laughlinreserve}, we
can in fact retain a positive fraction of the interaction among
the spectators. To express the significance of this additional
term in the original variables, define
\begin{equation}\label{HD}
 H=\sum_{|I|=3}P_I,\qquad
 D=\sum_{\substack{|I|=|J|=3\\ I\cap J=\varnothing}}P_I P_J .
\end{equation}
Here $H$ acts on the original $N$ bosons, and $D$ counts
\emph{ordered} pairs of disjoint triples. Each term of $D$ is
positive since the two projectors commute. We have the operator identity
\begin{equation}\label{lift}
 B_N^\dagger V_M B_N=D .
\end{equation}
Indeed, in the expectation value on $f=B_N\psi$, a spectator
projection commutes with the projection on the marked triple.
The factor $C_N$ from extraction converts the choice of one
fixed mark into a sum over all marks by Bose symmetry of $\psi$.
Either member of a disjoint pair can be the mark. Thus, for
arbitrary $\psi$, we have
\begin{align}
 h&=\norm f^2=\av H_\psi,&
 v&=\leg f{V_M f}=\av D_\psi,& W&=h+v,\label{totals}\\
 \leg f{\bH f}&=\norm{H\psi}^2 .\nonumber
\end{align}
For $c,\eta>0$ a lower bound $ch+\eta v$ on the last
expression is equivalent to $H^2\succeq cH+\eta D$.

For a normalized eigenstate with energy $E>0$, such an estimate
would imply
\begin{equation}\label{energyinterpretation}
 E\ \ge\ c+\eta\,\leg{\widehat f}{V_M\widehat f},
 \qquad \widehat f=E^{-1/2}B_N\psi .
\end{equation}
Thus, if $E$ is close to $c$, the state obtained on extracting
a triple in the interacting channel must itself have small
interaction energy among the remaining particles. The same
coefficient $\eta$ will play a role in going from the plane to
the sphere. The estimates on occupation numbers naturally involve
$h+v$. An error small compared with $h+v$ need not be small
compared with $h$ when the particle number is allowed to increase
without restriction. Retaining positive margins in both
coefficients allows us to control such errors uniformly.

\section{The gap bound}\label{statement}

We specify the corresponding operators on the sphere before
stating our result. At integer flux $F\ge0$ write
$\mathcal V_F=\Sym^F\C^2$ for the one-particle spin space. The maximal-spin multiplet of the
marked triple is described by $\mathcal V_{3F}$. Let $B_N$ project the
last three particles onto this multiplet, identify it isometrically
with $\mathcal V_{3F}$, and multiply by $\sqrt{C_N}$. Thus the auxiliary
space is now $\KK_M=\Sym^M \mathcal V_F\otimes \mathcal V_{3F}$. For $F\ge1$ the planar
substitution in Eq.~\eqref{extractionmap} still implements the
map in suitable stereographic coordinates, but the inner product,
and hence the reconstruction, changes as described in
Sec.~\ref{sphere}. The identities in Eqs.~\eqref{gramdef},
\eqref{lift}, and~\eqref{totals} hold without change. We use
$H_N$ on the plane and $H_{N,F}$ on the sphere, suppressing
the indices when both cases are intended.

\begin{theorem}\label{gap}
For every $N\ge3$ on the plane, and for every $N\ge3$ and
$F\ge F_0$ on the sphere, with $F_0$ independent of $N$,
\begin{equation}\label{spectatortarget}
 \leg f{\bH f}\ \ge\ \frac{2}{15}\norm f^2+
                 \frac9{125}\leg f{V_M f},
 \qquad f\in\mathcal W_M=\overline{\Ran B_N}.
\end{equation}
Equivalently, on the original bosonic Hilbert space,
\begin{equation}\label{eq:main}
 \boxed{\displaystyle H^2\succeq\frac{2}{15}H+\frac9{125}D .}
\end{equation}
In particular,
\begin{align}
 \inf_{N\ge3}\Delta(H_N)&\ge\frac{2}{15},&
 \liminf_{F\to\infty}\inf_{N\ge3}\Delta(H_{N,F})&\ge\frac{2}{15}.
 \label{gaplimits}
\end{align}
In addition,
\begin{equation}\label{allflux}
 \inf_{\substack{F\ge0\\ N\ge3}}\Delta(H_{N,F})>0 .
\end{equation}
\end{theorem}

To see the equivalence, apply Eq.~\eqref{spectatortarget} to
$f=B_N\psi$ and use Eq.~\eqref{totals}. Conversely,
Eq.~\eqref{eq:main} gives Eq.~\eqref{spectatortarget} on the range
of $B_N$, hence also on its closure by continuity at fixed $N$. Each of $H$
and $\bH$ is bounded by $C_N I$.
The restriction to $\mathcal W_M$ in Eq.~\eqref{spectatortarget}
is essential. We do not assert a strictly positive lower bound
on the entire auxiliary space. Equation~\eqref{gaplimits}
follows by spectral calculus, since $D\succeq0$. If there is no
zero mode, $\Delta$ denotes the bottom of the spectrum.
On the plane the bound applies in every angular momentum sector.
On the sphere, using uniqueness of the zero mode at $F=N-2$ for
even $N$~\cite{ReadRezayi1996,Read2006}, we obtain in particular
the thermodynamic neutral gap bound
\begin{equation}\label{neutral}
 \liminf_{\substack{N\to\infty\\N\ {\rm even}}}
             \Delta(H_{N,N-2})\ge\frac{2}{15}.
\end{equation}
Only this interpretation makes use of uniqueness. For each fixed
$F\ge1$ we give an explicit estimate in Eq.~\eqref{spin-fixed}.
We obtain neither a numerical threshold $F_0$ nor a numerical
lower bound for the infimum in Eq.~\eqref{allflux}.

\topic{Relation to other work}
In the same normalization, Canli~\cite{Canli2026} obtains a lower
bound exceeding $0.05205$ on the plane and an explicit $1/20$
at \emph{every} positive spherical flux. Our bound of $2/15$
is larger in the regimes in which it applies. The treatment of
finite flux in Ref.~\cite{Canli2026} is of particular interest in
this connection. Small fluxes are treated separately, and polynomial
matrix inequalities are verified on intervals of the inverse flux
to cover the remaining range. The Lean verification described in
Sec.~14 of version 3.1 of that work concerns the bound $1/25$ in
planar polynomial sectors.

The relation between the two approaches extends beyond the use
of the square of the Hamiltonian. Up to the order of the tensor
factors, the map $W_N$ of Sec.~4 of Ref.~\cite{Canli2026} is our
reconstruction $B_N^\dagger$ (we use the symbol $W_N$ for a
subspace). In particular, grouping products of two triple
projections by the size of their union, as in that work, gives
the terms with $3+b$ particles for an exchange of $b$ spectators
in Eq.~\eqref{raw}. The five-particle contribution, for example,
is exactly the term with the signed two-particle contact in
Eq.~\eqref{sidebyside}, evaluated on $B_N\psi$. A local test on
the tag and $b$ spectators can equally well be reconstructed on
$3+b$ original particles and summed over subsets. The counting
identity underlying this correspondence is
\[
 \binom N{3+b}\binom{3+b}3=\binom N3\binom{N-3}b .
\]
The two sides count the same choices according as one first
specifies the subset or the marked triple. Some of the positive
squares also have a common interpretation. In particular, the
operations of removing and returning one spectator and of
removing two and returning one in Sec.~\ref{grams} occur in
the first two families of Eq.~(5.2) of Ref.~\cite{Canli2026}.
The choices of tests and the estimates on the remaining channels
differ. We make use also of the direct insertion of two spectators
and of occupation estimates involving several orbitals about the
same point.

Our first research draft~\cite{SeidelTangMRFirst2026} gives
$H^2\succeq(39/500)H+(33/500)D$ in the regimes of
Eq.~\eqref{eq:main}. We develop here the stronger result of
Theorem~2 of Ref.~\cite{SeidelTangMRTwoChannels2026}. The proof
has two related parts. In Sec.~\ref{constraints} we describe
the restrictions on the state of a spectator pair. By an
analytical argument given in Appendix~\ref{old}, all potentially
unfavorable contributions can be reduced to two pair channels,
of relative degrees five and seven. The positive squares and
occupation estimates of Secs.~\ref{grams} and~\ref{coherent}
suffice to control these two channels. Applying the same tests
directly to the full expression for the energy, with a different
choice of coefficients, gives the stronger bound
in Eq.~\eqref{spectatortarget}. Both estimates use a finite
computer-assisted calculation, described in Sec.~\ref{certificate}
and Appendices~\ref{separated} and~\ref{details}. The numerical optimization serves only to identify suitable
coefficients. Once these are specified by the integer data
provided in Ref.~\cite{SeidelTangMRArchive2026}, the verification
of all requisite finite inequalities proceeds by integer and
rational arithmetic, using rigorous interval bounds wherever
necessary. In particular, the proof is independent of the
accuracy of the numerical optimization and involves no
floating-point comparisons.
Section~\ref{sphere} establishes uniformity of the large-flux
limit, and Sec.~\ref{small} treats fixed flux. No gap estimate
for a Laughlin Hamiltonian is used in this proof.

\section{Constraints on the spectator amplitudes}\label{constraints}
\subsection{From a labeled exchange to a sum over pairs}

The exchange of two spectators probes a particular state of the
pair. To retain the information needed to bound its weight, we
introduce reduced densities. For $b=1,2,3$ first trace
$\ket f\bra f$ over all but $b$ specified spectators and the tag.
Multiply by $\binom Mb$. Separate the common center and take the
diagonal block of degree $m$ in the $b$ relative modes, tracing
out the center. Write the resulting matrix as $\rho^{(b)}_m$.
For any one operator on those relative modes with blocks $A_m$
preserving the degree, spectator symmetry gives
\begin{equation}\label{density}
 \sum_{|I|=b}\leg f{A_I f}
 =\binom Mb\leg f{A_{\{1,\ldots,b\}}f}
 =\sum_m\Tr(A_m\rho^{(b)}_m),\qquad
 \sum_m\Tr\rho^{(b)}_m=\binom Mb h .
\end{equation}
Here $A_I$ is the labeled copy of the operator on $I$ and the tag.
All densities are positive and vanish if $M<b$. The final
inequalities use real symmetric coefficient matrices, so they
depend only on the real parts of the densities in our oscillator
bases. We keep the full densities when testing coherent states
at specified positions.

For two clusters of masses $a,b$ with normalized COM coordinates
$t_a,t_b$ use the convention
\begin{equation}\label{jac}
 c=\frac{\sqrt a\,t_a+\sqrt b\,t_b}{\sqrt{a+b}},
 \qquad r=\frac{\sqrt a\,t_b-\sqrt b\,t_a}{\sqrt{a+b}} .
\end{equation}
A mass counts the particles whose COM the coordinate represents.
Write $[s]_q=s^q/\sqrt{q!}$. For one spectator $\rho^{(1)}_q=S_q$
is the scalar weight of $[r_i]_q$, summed over $i$. In particular
$S_q$ here denotes an expectation value. For two spectators suppress
their labels on $w,u$ in Eqs.~\eqref{pairchange} and~\eqref{pairmode}.
In the basis
\begin{equation}\label{pairbasis}
 [w]_{n-2j}[u]_{2j},\qquad 0\le j\le\lfloor n/2\rfloor ,
 \qquad Y_n=\rho^{(2)}_n,\quad T_n=(Y_n)_{00},
\end{equation}
only even powers of $u$ occur by symmetry. For one pair in
Eq.~\eqref{raw} the projection sets $u=0$, selecting $j=0$ in
Eq.~\eqref{pairbasis}. Its degree-$n$ expectation is therefore
$(-2/3)^nT_n/\binom M2$ for $M\ge2$. Summing the pairs cancels
the denominator. We obtain the identity
\begin{equation}\label{sq}
 \boxed{\displaystyle
 \leg f{\bH f}=h+v+3\sum_{q\ge0}(-1/3)^q S_q
                   +3\sum_{n\ge0}(-2/3)^n T_n .}
\end{equation}
This is the form of the square we shall estimate. A bound on
$\Tr Y_n$ treats all internal states of a pair on an equal footing.
Only one of them contributes to Eq.~\eqref{sq}.

\subsection{The forbidden one-quantum channel}

Keep $Z_i$ and the remaining spectators fixed. At $r_i=0$, the
particle $i$ and the three original tagged particles coincide.
The derivative of the extracted polynomial in the $r_i$ direction
acts, apart from the extraction normalization, as
\[
 \frac{1}{2\sqrt3}
 \left(3\partial_{z_i}-\partial_x-\partial_y-\partial_z\right)\psi .
\]
The four derivatives agree there by Bose symmetry. Hence $S_1=0$.
This argument is pointwise in every other coordinate, so it also
excludes a whole row of the pair amplitude at each fixed $n$.

To see which row, first couple spectator $i$ to the tag and then
spectator $j$ to their common center. If $s_j$ is the second
relative coordinate, substitution in Eq.~\eqref{jac} gives
\[
 w=\sqrt{5/8}\,r_i+\sqrt{3/8}\,s_j,\qquad
 u=\sqrt{3/8}\,r_i-\sqrt{5/8}\,s_j .
\]
We will use several changes of this form. For $s=\sqrt{1-p^2}$
denote by $R_p^l$ the action of $(X,Y)\mapsto(pX+sY,sX-pY)$ on
normalized monomials of degree $l$. With indices counting the
powers of the first variable,
\begin{equation}\label{ref}
 R_p^l(i,j)=\sqrt{\frac{\binom lj}{\binom li}}\,
 [X^iY^{l-i}](pX+sY)^j(sX-pY)^{l-j}.
\end{equation}
This matrix is real symmetric and orthogonal. Define
\begin{equation}\label{pairrotation}
 P_n(a,j)=R_{\sqrt{5/8}}^n(a,n-2j),\quad
 L_n=P_n(1,\cdot)^\dagger P_n(1,\cdot).
\end{equation}
A row outside $0\le a\le n$ is zero, in particular $L_0=0$.
The columns of $P_n$ are orthonormal. In the new basis the
density is $P_nY_nP_n^\dagger$, with zero row and column at $a=1$.

Let $p_n=P_n(1,\cdot)$ for this paragraph. Since $Y_n$ is positive
and supported in $\ker p_n$, the largest possible fraction of its
trace in the contact component is at most the squared length of
the projection of $e_0$ into that kernel. Thus for $p_n\ne0$
\begin{equation}\label{nullprice}
 T_n\le\left(1-\frac{|p_n(0)|^2}{\norm{p_n}^2}\right)\Tr Y_n .
\end{equation}
For $n=1$ this gives $T_1=0$. At $n=3$ the squared entries of
$p_3$ are $135/512$ and $5/512$. At $n=5$ those of $p_5$ are
$\bigl(2025,\,7290,\,6125\bigr)/32768$.
Consequently
\begin{equation}\label{fiveprice}
 T_3\le\frac1{28}\Tr Y_3,\qquad
 T_5\le\frac{2683}{3088}\Tr Y_5 .
\end{equation}
Already at degree five the four-particle restriction by itself
allows most of the pair weight to be in contact. We therefore
ask which of these amplitudes can coexist with a third spectator.

\subsection{A third spectator}

For spectator $k$, let $y$ be its relative coordinate against the
mass-five cluster of the first pair and the tag. At total relative
degree $m$ use the basis
\[
 [w]_{n-2j}[u]_{2j}[y]_{m-n},\quad
 0\le n\le m,\quad 0\le j\le\lfloor n/2\rfloor,\qquad
 U_m=\rho^{(3)}_m .
\]
The basis is symmetric in the first pair. Symmetry involving $k$
is a constraint on $U_m$. When the three spectators are put in
contact, their COM relative to the tag is
$\sqrt{4/5}\,w+\sqrt{1/5}\,y$, by Eq.~\eqref{jac}. Expanding its
normalized $m$th power gives the unit vector $z_m$ and the
corresponding contribution $Z_m$ to $v$,
\begin{equation}\label{vecz}
 (z_m)_{n,j}=\mathbf{1}_{j=0}\sqrt{\binom mn\,4^n/5^m},\qquad
 Z_m=z_m^\dagger U_m z_m,\qquad \sum_m Z_m=v.
\end{equation}
The counting factor $\binom M3$ is already included in $U_m$.

\begin{lemma}\label{null}
On extracted amplitudes we have
\begin{align}
 S_1&=0,\qquad \Tr(L_nY_n)=0,\qquad
 \Tr\left[\left(\bigoplus_{n=0}^m L_n\right)U_m\right]=0,
 \label{nullone}\\
 Z_m&=0\quad(m\text{ odd}),\qquad
 \Tr[(I-J_m)U_m]=0 .\label{nullthree}
\end{align}
Here $J_m$ is the exchange of the second and third spectators
compressed to the pair-symmetric basis. Its entries are
\begin{equation}\label{J}
 (J_m)_{(n,i),(n',j)}
 =\sum_{a=0}^{\min(n,n')}P_n(a,i)P_{n'}(a,j)
            R_{1/5}^{m-a}(n-a,n'-a).
\end{equation}
\end{lemma}
\begin{proof}
Equation~\eqref{nullone} follows from the derivative at
four-particle coincidence with the other coordinates arbitrary.
In Eq.~\eqref{vecz} the two triples are interchangeable, and
interchange reverses their relative coordinate, proving the
odd-degree constraint. For Eq.~\eqref{J}, couple the first
spectator to the tag before adding the other two. Their exchange
leaves $r_i$ unchanged. The two remaining relative coordinates
transform by the reflection in Eq.~\eqref{ref} with $p=1/5$.
Indeed, if the common cluster has mass $a$ and the two added
blocks have equal mass $b$, applying Eq.~\eqref{jac} twice gives
\begin{equation}\label{blockreflection}
 \begin{pmatrix}r_{\rm first}\\r_{\rm second}\end{pmatrix}
 \mapsto
 \begin{pmatrix}p&\sqrt{1-p^2}\\\sqrt{1-p^2}&-p\end{pmatrix}
 \begin{pmatrix}r_{\rm first}\\r_{\rm second}\end{pmatrix},
 \qquad p=\frac{b}{a+b}.
\end{equation}
Here $a=4,b=1$. At fixed occupation $a'$ in $r_i$ there remain
$m-a'$ quanta for the reflection. Changing basis on both sides
and summing over that occupation gives Eq.~\eqref{J}. The full
exchange fixes the amplitude by symmetry, so its compression has
expectation $\Tr U_m$.
\end{proof}

\subsection{Why two channels remain}\label{why}

The comparison in Eq.~\eqref{sidebyside} left open how to
estimate the \emph{sum} of the signed pair exchanges.
Even the small factor at $n=3$ in Eq.~\eqref{fiveprice}
is useful only if the weight on its right can itself be controlled
uniformly in $M$.

Here is a more quantitative description of the difficulty.
The positive squares and occupation estimates introduced below
give the following planar comparison by hand,
\begin{align}
 \leg f{\bH f}&\ge\mathcal L,\nonumber\\
 \mathcal L&=.074h+.70v+\mathcal P+\mathcal R-.314T_5-.073T_7,
 \label{margin}\\
 \mathcal P&=2S_0+.23S_2+2.88T_0+1.45T_2+.56T_4+.168T_6+.034T_8,\nonumber\\
 \mathcal R&=.24X_2+.115X_3+.023X_4+.218Y'_2+.070Y'_3
                         +.05C_1+.16C_2 .\nonumber
\end{align}
All terminating decimals in inequalities are exact rationals.
The terms $X_k,Y'_k$ are squared norms obtained by splitting the
tag in Eqs.~\eqref{singinsert} and~\eqref{pairinsert}.
The remainders $C_1,C_2$ are nonnegative by the occupation
bounds in Eq.~\eqref{rem}. Appendix~\ref{old} derives
Eq.~\eqref{margin}. In particular it gives
$T_3\le .622S_0+.123v$ by placing a second spectator at a
specified distance from a first one in contact with the tag.

Thus the question left by this estimate is whether the two odd
pair weights can exhaust the available positive terms. We prove
\begin{equation}\label{central}
 .314T_5+.073T_7
    \le .0585h+\tfrac23v+\mathcal P+\mathcal R
\end{equation}
on the plane and, with the scalar formulas evaluated on spin
channels, on sufficiently large spheres. This is equivalent to
$\mathcal L\ge .0155h+v/30$. It explains how to obtain a gap
even after discarding many of the positive contributions in
Eq.~\eqref{sq}. To obtain Theorem~\ref{gap}, we apply the tests
directly to Eq.~\eqref{sq}, preserving these contributions.
Section~\ref{certificate} gives both calculations.

\section{Positive squares from extraction and insertion}\label{grams}

The vector $f$ permits us to calculate more than the probability
of finding a pair in a given state. We can remove that pair and
put back a single spectator, keeping the joint COM. The resulting
amplitude has the same number of spectator coordinates as an
amplitude obtained by removing just one spectator. Their overlap
is sensitive to the pair state. In the norm of the first amplitude
the returning spectator can exchange with a third one. Positivity
of the two-by-two Gram matrix already relates a pair to a triple.
We use larger Gram matrices to test several channels at once.

\subsection{Counting the symmetric insertions}

For example, first write $f$ in coordinates $r_i,Z_i$ with
the other spectators fixed. Likewise, for a pair use $w,u$ and
the normalized mass-five center. A single extraction $E^1_a$
and a pair extraction $E^2_{nj}$ have the expansions
\begin{align}
 f&=\frac1{\sqrt M}\sum_{a\ge0}[r_i]_a
            (E^1_a f)(\mathbf z_{\widehat i};Z_i),\nonumber\\
 f&=\frac1{\sqrt{\binom M2}}\sum_{n,j}[w]_{n-2j}[u]_{2j}
      (E^2_{nj} f)(\mathbf z_{\widehat{ij}};c),
 \label{twoexpansions}
\end{align}
where $c$ in the second line is the joint center. We assume
$M\ge1$ and $M\ge2$, respectively, and set impossible extractions
to zero. Thus $\norm{E^1_a f}^2=S_a$, while $(Y_n)_{ij}=\leg{E^2_{nj}f}{E^2_{ni}f}$
with the density convention of Eq.~\eqref{density}. In the Gram
identities below we take the real parts of the entries on both
sides. The order of the two vectors in each inner product then
makes no difference, and the Gram matrices are positive on real
coefficient vectors.

Conversely, let $I^a_l$ split a tag of mass $a+1$ into one of
mass $a$ and one spectator with relative wave function $[r]_l$
as in Eq.~\eqref{jac}. This is the adjoint of the corresponding
extraction. In particular it symmetrizes the new slot with all
old ones. For insertion of $b$ spectators into $l$ old slots,
the normalization multiplying the orthogonal symmetrizer is
$\sqrt{\binom{b+l}b}$. All these maps are bounded at fixed $M$.

Here is the counting identity for insertion. Let $u,u'$ have $b$ new symmetric
spectator slots and $l$ ordinary symmetric slots. With $\mathcal S$ the orthogonal
symmetrizer of all $b+l$ slots,
\begin{equation}\label{count}
 \binom{b+l}b\leg{\mathcal S u}{\mathcal S u'}
 =\sum_{j=0}^{\min(b,l)}\binom bj\binom lj
   \leg{u}{\tau_j u'} ,
\end{equation}
where $\tau_j$ exchanges $j$ new with $j$ ordinary slots. The cosets of the subgroup
preserving the two sets of slots correspond to the choices of the new set. Grouping
those choices by the number replaced proves Eq.~\eqref{count}.

\subsection{One spectator removed and returned}
First consider the return of the same number of spectators.
In $I^3_{i+d}E^1_i$ the first step removes relative degree $i$
and the second restores $i+d$. Fixing the shift $d$ ensures that
different choices of $i$ change the total degree by the same amount.
The upper limits on indices below specify a finite collection of
tests. The identities themselves apply to arbitrary finite lists.
An entry with an absent label contributes zero.

For $d\in\mathbb Z$, form the Gram matrix $\mathcal G_d$ of
$ I^3_{i+d}E^1_i f$, with $\max(0,-d)\le i\le17$, $i\ne1$. For $d=0$ append the vector $f$ with label $*$. Then
\begin{align}
 (\mathcal G_d)_{ij}
 &=\delta_{ij} S_i+
 2\sum_{n\ge\max(i,j)}
 R_{1/4}^{n+d}(i+d,j+d)(P_n Y_n P_n^{\dagger})_{ij},\label{g}\\
 (\mathcal G_0)_{i*}&=S_i,\qquad
 (\mathcal G_0)_{**}=h.\nonumber
\end{align}
Indeed, the identity term of Eq.~\eqref{count} contracts equal inserted modes. The
exchange term swaps the inserted spectator with another spectator against the
mass-three mark. Equation~\eqref{blockreflection} with $a=3,b=1$ gives the reflection parameter $1/4$.
Relative degree $n$ before the operation becomes $n+d$ afterwards, and the
coefficient is $M(M-1)=2\binom M2$. The extra column follows by adjointness.

\subsection{Two spectators removed and one returned}
Here the tag of mass five left by the pair extraction splits
into a spectator and a tag of mass four. The resulting vectors have
$M-1$ spectators. Form the Gram matrix $\mathcal K_d$ from
\[
 I^4_{n+d}E^2_{nj} f,\qquad
 \max(0,-d)\le n\le11,\quad 0\le j\le\lfloor n/2\rfloor .
\]
For $d\le0$ and $d\ne-1$, append $E^1_{-d} f$. With $\alpha=(n,i)$ and $\beta=(n',j)$, we get
\begin{align}
 (\mathcal K_d)_{\alpha\beta}
 &=\delta_{nn'}(Y_n)_{ij}
 +3\sum_{m\ge\max(n,n')} R_{1/5}^{m+d}(n+d,n'+d)
     (U_m)_{\alpha\beta},\label{k}\\
 (\mathcal K_d)_{(n,i),*}
 &=\sqrt2\,(Y_n P_n^{\dagger})_{i,-d},\qquad
 (\mathcal K_d)_{**}=S_{-d}.\nonumber
\end{align}
The direct term again contracts equal inserted modes. The returned
spectator exchanges with any one of the $M-2$ spectators that were
left untouched by the extraction. Equation~\eqref{blockreflection}
now has $a=4,b=1$. Its multiplicity is $\binom M2(M-2)=3\binom M3$. For the appended
column, the single extraction leaves a spectator against the mass-four
tag. Because the other vector has inserted degree $n+d$, the original pair must
have degree $-d+(n+d)=n$. Its first extracted degree is $-d$, giving the row of
$P_n$. The normalization factor before passing to $Y_n$ is
$\sqrt{M\binom M2(M-1)}=\sqrt2\binom M2$. These formulas also hold for $M<2$ by
direct inspection of the surviving vectors.

As an example take $d=0$, the pair label $(5,0)$ and the extra
vector $E^1_0 f$. The corresponding principal minor gives
\begin{equation}\label{exampleminor}
 2|(Y_5P_5^\dagger)_{0,0}|^2
 \le S_0\left[T_5+
 3\sum_{m\ge5}R_{1/5}^m(5,5)(U_m)_{(5,0),(5,0)}\right].
\end{equation}
The displayed modulus also holds for the full complex matrix,
by taking the Hermitian Gram matrix of these two vectors.
The overlap on the left involves the other entries of the first
row of $Y_5$, even though the contact weight in the square is
just $T_5$. Keeping also the label $(7,0)$ tests linear
combinations of the two troublesome amplitudes.

\subsection{Two spectators inserted}

We can also split the original tag directly, without first
extracting another particle. This gives tests that involve only
$h,S,Y$. The initially distinguished particle in the split
triple serves as the new tag and is excluded from the spectator
symmetrization.
For $k=0,1,2,3,4$, split the mass-three mark into a unit mark and two new
spectators. In the new triple let $b$ be the normalized coordinate of the spectator
pair against the unit mark and $u$ the internal pair difference. Use the normalized
basis $[b]_{k-2i}[u]_{2i}$, $0\le i\le\lfloor k/2\rfloor$, and the insertion
normalization of Eq.~\eqref{count}. Write $\mathcal X_k$ for the Gram matrix and
$\mathsf C_k(l,i)=R_{1/2}^{k}(l,k-2i)$. Then
\begin{align}
 (\mathcal X_k)_{ij}
 ={}&\delta_{ij}h+
 2\sum_{l=0}^k \mathsf C_k(l,i)\mathsf C_k(l,j)\sum_{q\ge0}R_{1/3}^{q+l}(l,l)S_q \label{x}\\
 &+\sum_{n\ge2\max(i,j)}
 R_{2/3}^{n+k-2i-2j}(k-2i,k-2j)(Y_n)_{ij}.\nonumber
\end{align}
For one exchange, first couple the unit tag at $z_0$ with the
shared new spectator at $z_1$, and add the exchanged spectator
at $z_2$ last. If $r=(z_1-z_0)/\sqrt2$ and
$s=(2z_2-z_0-z_1)/\sqrt6$, then
\[
 b=\frac{z_1+z_2-2z_0}{\sqrt6}
        =\frac12s+\frac{\sqrt3}2r,\qquad
 u=\frac{z_2-z_1}{\sqrt2}=\frac{\sqrt3}2s-\frac12r .
\]
The sign chosen for $u$ is immaterial because its powers are even. This gives $\mathsf C_k$. The first mode is unchanged,
forcing equal last degrees $l$. The reflection for exchanging the last spectator is
the one in Eq.~\eqref{blockreflection} with $a=2,b=1$. For two exchanges the
internal degrees $2i,2j$ must match the opposite spectator pair. Removing these
degrees leaves $n+k-2i-2j$ to the reflection with $p=2/3$. The two counts in
Eq.~\eqref{count} are $2M$ and $\binom M2$. As a check, $\mathcal
X_0=h+2\sum_q(-1/3)^q S_q+\sum_n(-2/3)^n T_n$.

\subsection{The scalar insertions}
A single insertion splitting the mass-three mark into mass two and a new spectator
in relative degree $k$ gives, by the same count, a squared norm
\begin{equation}\label{singinsert}
 X_k=h+\sum_{j\ge0}R_{1/3}^{j+k}(k,k)S_j .
\end{equation}
For two insertions take the first diagonal entry in Eq.~\eqref{x}. It is
\begin{equation}\label{pairinsert}
 Y'_k=(\mathcal X_k)_{00}
 = h+2\sum_{a=0}^k\binom ka 3^{k-a}4^{-k}
    \sum_{j\ge0}R_{1/3}^{j+a}(a,a)S_j
    +\sum_{j\ge0}R_{2/3}^{j+k}(k,k)T_j .
\end{equation}
Each expression is nonnegative on the entire auxiliary space.
The two scalar expressions have different uses. The single insertion
changes only the coefficients of $h,S_j$ in the square. The double
insertion changes the pair coefficients as well. It is this last
freedom that gives the sign estimates in Appendix~\ref{old}.

\section{Occupation estimates for the spectators}\label{coherent}

The Gram matrices compare correlations of different orders.
To make the comparison uniform in $M$ we also need a bound on
the number of spectators that can be close to the tag. In the
bosonic Laughlin problem two particles in the same coherent
orbital already contribute a contact. Here two spectators in that
orbital need cost no energy at all. A third necessarily contributes
to $V$.

\subsection{Counting particles in one coherent orbital}
We label number states by orbital indices and coherent states
by displacement amplitudes. Thus $\ket z=D(z)\ket0$ with $(D(z)u)(t)=\exp(zt-|z|^2/2)u(t-\bar z)$. Here $D(z)$
denotes displacement and the operator $D$ without an argument still counts disjoint
contacts. The annihilator $a(\xi)$ contracts one of $M$ symmetric slots against
$\xi$ and multiplies by $\sqrt M$. Write $n_z=a(\ket z)^{\dagger}a(\ket z)$. A
coherent triple has zero internal degree, so
\begin{equation}\label{occup}
 \binom{n_z}3\preceq V,\qquad n_z\preceq2+\binom{n_z}3.
\end{equation}
These inequalities also hold on the sphere for spin coherent states. The first
follows by summing the rank-one inequality for each triple, the second by testing
integer occupations.

We use the following operation repeatedly. At fixed $z$ tensor
an occupation inequality with the positive tag projector onto
$D(\sqrt3 z)\ket p$, then integrate with $3\dd^2z/\pi$.
A term independent of $z$ on the spectator side can be taken
outside the tag integral. In particular $I+V$ then contributes
exactly $W$. For example, with $\Pi_p(z)=D(\sqrt3z)\ket p\bra pD(\sqrt3z)^\dagger$,
\[
 \int \leg f{[(I+V)\otimes\Pi_p(z)]f}\,\frac{3\dd^2z}{\pi}
  =\leg f{(I+V) f}.
\]
The factor three is the Jacobian for the tag displacement. Terms involving $n_z$ must first be
evaluated in relative coordinates.
For $p\ge0$ and $b=1,2,3$ put
\[
 b_{p,q}^{(b)}=\frac3{3+b}\binom pq
 \left(\frac b{3+b}\right)^q\left(\frac3{3+b}\right)^{p-q},
 \qquad
 (A_p,B_p,C_p')=\sum_{q=0}^p
 \big(b_{p,q}^{(1)}S_q,b_{p,q}^{(2)}T_q,b_{p,q}^{(3)}Z_q\big).
\]
These are the expectations of $\binom{n_z}b$ after conditioning the mark on the
oscillator state $p$ displaced by $\sqrt3 z$ and integrating with $3\dd^2z/\pi$. To
see this, the $b$ spectators are in their common coherent orbital. Their internal
modes are in the vacuum. Inverting Eq.~\eqref{jac} expands the marked power with the
binomial probabilities shown above. The center displacement is $\sqrt{3+b}\,z$.
Integration of the displaced matrix unit $\ket l\bra{l'}$ gives $\delta_{ll'}I$ with
normalized phase space measure, by the orthogonality relation for Weyl displacements
(or by Gaussian integration of generating coherent vectors). The change of measure
gives $3/(3+b)$.
The same conditioning of the identity gives $h$. For example $p=0$ gives $A_0=3S_0/4$, $B_0=3T_0/5$ and
$C'_0=Z_0/2$ in this integrated notation.
The four nonnegative forms used below are
\begin{equation}\label{scalar}
 2h+C_p'-A_p,\quad h+2C_p'-B_p,\quad
 A_p+3C_p'-2B_p,\quad h+B_p-A_p .
\end{equation}
They result from substituting $l,\binom l2,\binom l3$ for $A_p,B_p,C_p'$ and $1$ for
$h$. The third polynomial is $l(l-2)(l-3)/2$ and the fourth is $(l-1)(l-2)/2$. The
first two follow directly for $l=0,1,2$ and by successive differences for $l\ge3$.

\subsection{Three orbitals about the same point}\label{local}

The preceding inequalities use one occupation at a time. Consider
instead a spectator in orbital zero and a second one in orbital
one about the same point. If a third spectator occupies orbital
one, this configuration contributes to the contact with COM
degree two. A configuration with two particles in orbital zero
and one in orbital two can contribute to the very same amplitude.
These contributions may cancel. Keeping track of orbital two
allows us to bound the first even when the contact amplitude
itself vanishes.

In this subsection we first use local, unintegrated quantities. Let $a_0,a_1,a_2$ be
annihilators in the first three normalized oscillator orbitals displaced to the same
point. Put $n_i=a_i^{\dagger}a_i$. For any spectator vector $g$ let
\begin{align*}
 A_i&=\langle n_i\rangle_g,&
 B_0&=\left\langle\binom{n_0}2\right\rangle_g,&
 B_1&=\langle n_0 n_1\rangle_g,\\
 C'_0&=\left\langle\binom{n_0}3\right\rangle_g,&
 C'_1&=\left\langle\binom{n_0}2 n_1\right\rangle_g,&
 C'_2&=\norm{Q_2 g}^2,
\end{align*}
where
\begin{equation}\label{q2}
 Q_2=\frac{a_0^2a_2+\sqrt2\,a_0a_1^2}{\sqrt6}.
\end{equation}
Here $A_i,B_i,C'_i$ are contractions of one, two and three spectators, respectively,
onto internal vacuum and center degree $i$, with the unordered counts. For example
the normalized degree-one pair is $(\ket{10}+\ket{01})/\sqrt2$. Dividing its
annihilator by $\sqrt{2!}$ gives $a_0a_1$, so the expectation is exactly $B_1$. The
normalized degree-two triple has amplitudes $1/3$ on the three permutations of $200$
and $\sqrt2/3$ on those of $110$. Division by $\sqrt{3!}$ gives Eq.~\eqref{q2}.

For instance, in normalized occupation states of these three
orbitals one finds
\[
 Q_2\ket{2,0,1}=\frac1{\sqrt3}\ket{0,0,0},
 \qquad Q_2\ket{1,2,0}=\sqrt{\frac23}\ket{0,0,0}.
\]
Thus $\sqrt2\ket{2,0,1}-\ket{1,2,0}$ has zero $Q_2$ amplitude
and a nonzero expectation of $n_0n_1$.

\begin{lemma}[A pair in adjacent orbitals]\label{near}
For every integer $k\ge1$,
\begin{align}
 B_1&\le A_1+C'_1,\label{short}\\
 B_1&\le 2C'_1+\frac{k+1}{2}(A_0-2B_0+3C'_0)
          +\frac{21}{40k}A_2+\frac{63}{2k}C'_2 .\label{long}
\end{align}
\end{lemma}
\begin{proof}
The first bound is $l\le1+\binom l2$ times $n_1$ at $n_0=l$. For the second, on
$n_0\ge2$ use $n_0\le2\binom{n_0}2$. The remaining contribution is exactly the
expectation of $n_1$ on $n_0=1$. Write $P_l$ for the projection onto $n_0=l$ within
each particle sector. The integer inequalities
\[
 {\bf1}_{l=1}\le l-2\binom l2+3\binom l3=\tfrac12l(l-2)(l-3),\qquad
 j\le (k+1)/2+j(j-1)/(2k)
\]
follow by inspection and $(j-k)(j-k-1)\ge0$. Apply the second inequality to $j=n_1$ on $P_1g$. The
constant term is bounded using the first inequality, while the
factorial moment is
$\leg{P_1g}{n_1(n_1-1)P_1g}=\norm{a_0a_1^2P_1g}^2$.
Project Eq.~\eqref{q2} onto the output with zero occupation in orbital zero. Then
\[
 a_0a_1^2P_1 g=\sqrt3\,P_0Q_2g-2^{-1/2}a_0^2a_2P_2g.
\]
The second summand has squared norm at most $A_2$, since $a_0^2$ contributes exactly
$2$ to the squared norm on $P_2$. Consequently
\[
 \norm{a_0a_1^2P_1g}^2\le(\sqrt{A_2}+\sqrt{3C'_2})^2
 \le\tfrac{21}{20} A_2+63 C'_2.
\]
After division by $2k$ this is Eq.~\eqref{long}. All occupancies are bounded in a fixed particle sector.
\end{proof}

\subsection{Turning the orbital inequality into a channel test}
Write $D(z)$ for oscillator displacement. Contract the mark of $f$ against $D(\sqrt3
z)\ket p$, use orbitals $D(z)\ket i$ on the spectators, then integrate with
$3\dd^2z/\pi$. Let $A_{p,i},B_{p,i},C'_{p,i}$ be the respective integrated
quantities. For $b=1,2,3$ put $m^{(b)}_j=S_j,T_j,Z_j$ respectively and define
\begin{equation}\label{adjtest}
 U^{(b)}_{p,i}=\frac3{3+b}\sum_{j=0}^{p+i}
    \left(R_{\sqrt{3/(3+b)}}^{p+i}(i,j)\right)^2 m^{(b)}_j .
\end{equation}
Then $A_{p,i}=U^{(1)}_{p,i}$, $B_{p,i}=U^{(2)}_{p,i}$ and $C'_{p,i}=U^{(3)}_{p,i}$.
In fact, before displacement the degrees of the spectator center and the mark are
$i,p$. Changing to relative and joint center modes gives the reflection in
Eq.~\eqref{adjtest} up to the overall sign $(-1)^p$. Displacement moves only the
joint center, by $\sqrt{3+b}\,z$. Integrating the center matrix unit removes cross
terms and gives the stated factor.

For clarity, the identity used here is
\[
 \int D(z)\ket l\bra{l'}D(z)^{\dagger}\,\dd^2z/\pi=\delta_{ll'} I
\]
in the weak sense. Between coherent vectors $\ket x,\ket y$, replace the middle
vectors by coherent vectors $\ket u,\ket v$. Removing their four Gaussian
normalizations gives the integrand
$\exp(-|z|^2+(\bar x-\bar v)z+(y-u)\bar z+\bar x u+\bar v y)$.
Gaussian integration gives $\exp(\bar x y+\bar v u)$. Taking coefficients proves the
formula. One can first use finite oscillator polynomials, then pass by density using
the diagonal identity and Cauchy--Schwarz. The identity alone conditioned on the
mark integrates to $h$.

Thus Eqs.~\eqref{short} and~\eqref{long} hold with all quantities replaced by their
integrated versions at each $p$. The forms of Eq.~\eqref{scalar} use the same tests
with $i=0$. The two higher levels are essential to the argument of Lemma~\ref{near}.

\topic{Comparison with the return of a spectator}
The diagonal entries of $2P_nY_nP_n^\dagger$ count ordered pairs according to the
degree of the first spectator relative to the tag. The appended column in
Eq.~\eqref{k} tests the amplitude returning to the corresponding single extraction.
The remaining entries involve its exchange with a third spectator. The local test in Eq.~\eqref{long} uses a different restriction on the same densities. When a pair uses
orbitals zero and one with just one particle in orbital zero, the three-particle
contraction $Q_2$ can be small through cancellation. The estimate charges exactly
the competing orbital-two term for such cancellation.

\subsection{Uniform estimates on the individual degree blocks}

The finite verification will use a small positive diagonal
addition in each of a finite number of blocks. To subtract
these additions again we need estimates that do not grow with
the number of pairs or triples. For this purpose let the coherent
positions of the spectators vary independently.
Put $d_b(m)=\binom{m+b-1}{b-1}$ and $\pi_m(r)=\exp(-r)r^m/m!$, including $\pi_0(0)=1$.
\begin{lemma}\label{poisson}
For $r\ge0$,
\begin{equation}\label{poisson-eq}
 \sum_{m\ge0}\frac{\pi_m(r)}{d_b(m)}\Tr\rho^{(b)}_m
 \ \le\ c_b W,\qquad (c_1,c_2,c_3)=(8/3,5,20).
\end{equation}
In particular the individual bounds on $S_m,\Tr Y_m,\Tr U_m$ are
\begin{equation}\label{point}
 W\sqrt{m+1}\ \times\ \big(8,\;15(m+1),\;60\binom{m+2}2\big)
\end{equation}
respectively.
\end{lemma}
\begin{proof}
For arbitrary unit coherent orbitals $\xi_1,\ldots,\xi_b$ write $a_i=a(\xi_i)$,
$n_i=a_i^{\dagger}a_i$. For a spectator vector $g$ write $W_g=\|g\|^2+\leg g{Vg}$.
We first prove
\[
 \frac1{b!}\|a_b\cdots a_1g\|^2\le K_b W_g,
 \qquad (K_1,K_2,K_3)=(2,3,10).
\]
The first is Eq.~\eqref{occup}. For two, write $\gamma=\leg{\xi_1}{\xi_2}$.
Commuting $a_1$ past $a_2^{\dagger}$ and using Cauchy--Schwarz gives
\[
 \norm{a_2a_1g}^2=\leg{n_1g}{n_2g}-\gamma\leg{a_1g}{a_2g}
 \le\tfrac12\sum_{i=1}^2\langle n_i^2+|\gamma|n_i\rangle_g .
\]
Use $l^2+l\le6(1+\binom l3)$. For three, put $P=a_3a_2a_1$. Then
$P^{\dagger}P\preceq PP^{\dagger}$, since normal ordering a polynomial of
annihilators times its adjoint adds the squares of all nonzero derivatives, divided
by multi-index factorials. Indeed if $P=p(a)$ in the annihilators of an orthonormal
basis of the span, the product rule for derivatives gives
\[
 PP^{\dagger}=\sum_{\alpha}\frac1{\alpha!}
             ((\partial^\alpha p)(a))^{\dagger}((\partial^\alpha p)(a)).
\]
The term at $\alpha=0$ is $P^{\dagger}P$. In the Bargmann realization over this
finite span, $P^{\dagger}$ is multiplication by a product of three linear forms. The
arithmetic--geometric mean inequality applied to their squared absolute values
yields
\[
 \|P^{\dagger}g\|^2\le\frac13\sum_i\|(a_i^{\dagger})^3g\|^2
 \le60W_g ,
\]
since $(l+1)(l+2)(l+3)\le60(1+\binom l3)$ on nonnegative integers. The scalar
estimates follow by expansion for $l\ge3$ and inspection below three.

Now choose arbitrary coherent amplitudes in the $b$ relative modes of the marked
cluster. Translate all the single-slot amplitudes by a common displacement, with the
mark moving by $\sqrt3 z$. Apply the last bound to the vector obtained by
contracting the mark with its coherent state, and integrate with $3\dd^2z/\pi$. The
right side gives $K_b W$. On the left, the factor $1/b!$ produces exactly the
reduced density normalization. The joint center moves by $\sqrt{3+b}\,z$, so the
result is $3/(3+b)$ times the relative coherent expectation after tracing the
center. Averaging relative amplitudes uniformly over the complex sphere of squared
radius $r$ gives $\pi_m(r)I/d_b(m)$ at degree $m$, by the multinomial expansion and
unitary invariance. This gives Eq.~\eqref{poisson-eq}. Taking $r=m$ and using
$1/\pi_m(m)\le3\sqrt{m+1}$ proves Eq.~\eqref{point}. For $m\ge1$, integrate $\log x$
over $[1,m]$. By concavity its integral is at least the trapezoidal sum
$\log(m!)-\tfrac12\log m$. Thus $m!\le\e\sqrt m\,(m/\e)^m$. At $m=0$ the assertion
is immediate.
\end{proof}

For the higher degrees we can improve the right side of
Eq.~\eqref{poisson-eq} by retaining the overlaps of the different
coherent orbitals. We state the result here and prove it in
Appendix~\ref{separated}.
\begin{lemma}[Separation]\label{seplemma}
For the left side of Eq.~\eqref{poisson-eq} the following smaller upper bounds are valid.
\[
 \begin{array}{ll}
 b=2,\ r\ge10 & \tfrac72 h+\tfrac{17}4v,\\[2pt]
 b=3,\ r\ge21 & \tfrac{29}2 h+19v .
 \end{array}
\]
\end{lemma}

\section{The planar gap and the two residual channels}\label{certificate}

\subsection{A common set of inequalities for two different bounds}

We now combine the positive forms. We state the calculation for
abstract data so that it can also be applied to a limit of spherical
states. In particular, we allow part of $v$ to be missing from the
sum over fixed degrees in Eq.~\eqref{vecz}.

\begin{prop}\label{abstract}
Let $h,v\ge0$, $W=h+v$ and let $S_q,Y_n,U_m$ be positive scalar
and matrix data of the indicated sizes. Define $T_n,Z_m$ by
Eqs.~\eqref{pairbasis} and~\eqref{vecz}, requiring only
$\sum_m Z_m\le v$. Suppose the data satisfy
\begin{enumerate}
 \item the identities in Lemma~\ref{null},
 \item positivity of the matrices in Eqs.~\eqref{g}, \eqref{k},
 and~\eqref{x} and of the scalar forms in Eq.~\eqref{singinsert},
 \item the four inequalities in Eq.~\eqref{scalar} and the
 integrated versions of Eqs.~\eqref{short} and~\eqref{long}
 given by Eq.~\eqref{adjtest},
 \item the bounds in Lemmas~\ref{poisson} and~\ref{seplemma}.
\end{enumerate}
Then the following two estimates hold,
\begin{align}
 \mathcal Q&:=h+v+3\sum_{q\ge0}(-1/3)^qS_q
                  +3\sum_{n\ge0}(-2/3)^nT_n
            \ \ge\ .13340h+.07210v,\label{directest}\\
 \mathcal L&\ge .01556h+.03352v .\label{abstractineq}
\end{align}
Here $\mathcal L$ is the scalar expression in Eq.~\eqref{margin}
with $X_k,Y'_k,C_1,C_2$ expanded by Eqs.~\eqref{singinsert},
\eqref{pairinsert}, and~\eqref{rem}.
\end{prop}

\begin{proof}
We describe the subtraction of positive forms and give the resulting
bounds. The complete finite calculation, including the estimates on
all degrees outside the matrices, is specified in
Appendix~\ref{details}. The trace bounds of Lemma~\ref{poisson}
and the exponential decay in Eq.~\eqref{tensor} imply absolute
convergence of the expansions used here.

Denote either target by $\mathcal A$. Subtract a nonnegative
linear combination of the scalar tests and subtract
$\Tr(G\mathcal G)$ for each Gram matrix $\mathcal G$ and corresponding
positive multiplier $G$. For instance a rank-one multiplier
$G=aa^\dagger$ subtracts the squared norm of a linear combination
of the vectors defining $\mathcal G$. This is how one can retain
the interference terms in Eq.~\eqref{k}. The remainder is a lower
bound for $\mathcal A$.

Before subtraction the explicit coefficient $\nu_0$ of $v$ is
$1$ for $\mathcal Q$ and $.885$ for $\mathcal L$. Reserve
$\eta v$, where $\eta=.080$ and $.045$, respectively. Use
$(\nu_0-\eta)v\ge(\nu_0-\eta)\sum_m Z_m$ for the balance. The
result has the form
\begin{equation}\label{core}
 \mathcal A\ \ge\ c h+\eta v+\sum_q s_qS_q
       +\sum_n\Tr(A_nY_n)+\sum_m\Tr(\widehat B_mU_m).
\end{equation}
Here $s_q,A_n,\widehat B_m$ are the residual coefficients after
subtraction. We may add arbitrary multiples of the constraints in
Lemma~\ref{null} to their respective coefficients without changing
the right side on physical data.

For $n\le102$ and $m\le64$ the integer checks of
Appendix~\ref{details} give, after these additions,
\[
 \Tr(A_nY_n)\ge-\delta_2(n)\Tr Y_n,\qquad
 \Tr(\widehat B_mU_m)\ge-\delta_3(m)\Tr U_m .
\]
The functions $\delta_b$ consist of a small constant and a sum
of the Poisson weights in Eq.~\eqref{poisson-eq}. We chose these
weights so that the entire sum of errors can be estimated by a
single application of the occupation bound for each radius.
The negative $s_q$ and the remaining pair and triple blocks are
bounded separately using Eq.~\eqref{point}. Write $\ell W$ for
the sum of these upper bounds on the loss using Lemma~\ref{poisson}
alone. If $w_2,w_3$ are the respective total Poisson multipliers
at $r\ge10$ for pairs and $r\ge21$ for triples, Lemma~\ref{seplemma} gives
\begin{align}
 \mathcal A\ge&
 \left(c-\ell+\tfrac32 w_2+\tfrac{11}2w_3\right)h
 +\left(\eta-\ell+\tfrac34 w_2+w_3\right)v .\label{finalformula}
\end{align}
For example, for a pair at $r\ge10$ the change from $5W$ to
$7h/2+17v/4$ saves $3h/2+3v/4$ per unit of the multiplier.

The two independent sets of integer data in
Ref.~\cite{SeidelTangMRArchive2026} give the following strict
lower bounds on the coefficients in Eq.~\eqref{finalformula}.
The first two numerical columns omit the separation improvement.
\begin{center}
\begin{tabular}{@{}lcrrrr@{}}
\toprule
Input & Target & $c-\ell$ & $\eta-\ell$ & Final $h$ & Final $v$\\
\midrule
\texttt{square.json} & $\mathcal Q$ & .13110 & .07160 & .13340 & .07210\\
\texttt{two-channel.json} & $\mathcal L$ & .01205 & .03228 & .01556 & .03352\\
\bottomrule
\end{tabular}
\end{center}
This proves both estimates.
\end{proof}

\subsection{Conclusion on the plane}

For $f=B_N\psi$, Eq.~\eqref{sq} identifies $\mathcal Q$ with
$\leg f{\bH f}$. Equation~\eqref{directest} gives
Eq.~\eqref{spectatortarget}, since $.13340>2/15$ and
$.07210>9/125$. This proves Eq.~\eqref{eq:main} on the full plane.
Equation~\eqref{abstractineq} implies Eq.~\eqref{central} by rearranging
Eq.~\eqref{margin}. The direction of the comparison in
Eq.~\eqref{margin} matters here. A lower bound on $\mathcal Q$
alone cannot settle the question about the smaller form
$\mathcal L$. Conversely, the second calculation loses too much
in passing from $\mathcal Q$ to $\mathcal L$ to give the constant
$2/15$.

\section{The sphere and the uniformity of the large-flux limit}\label{sphere}

On the sphere the role of a relative degree is played by the amount
by which a total spin falls short of its maximum. At fixed degree
the recoupling coefficients tend to the oscillator matrix elements
used above. There is a difficulty with applying this observation
directly to the gap problem. Even for a normalized marked vector,
the traces of the two- and three-spectator densities sum to
$\binom M2$ and $\binom M3$, respectively. Thus a small error in
each exchange coefficient could still overwhelm our lower bound.
We shall control the density in \emph{each} degree in units of
$W=h+v$, and show that the exchange coefficients decay sufficiently
rapidly in that degree, uniformly in the flux.

\subsection{Triple extraction and reconstruction}

For flux $F\ge1$ the one-particle space is $\mathcal V_F=\Sym^F\C^2$, of
spin $F/2$. Using stereographic coordinates as in
Ref.~\cite{ReadRezayi1996}, we write a homogeneous polynomial in the
spinor $(u,v)$ as $u^F f(z)$, with $z=\sqrt F\,v/u$. The orthogonal
monomials have squared norms and normalized representatives
\[
 \norm{z^l}_F^2=\frac{F^l}{\binom Fl},\qquad
 \ket l_F=\sqrt{\binom Fl}\left(\frac z{\sqrt F}\right)^l,
 \qquad 0\le l\le F .
\]
Level zero is the highest weight. In the marked space
$\Sym^M \mathcal V_F\otimes \mathcal V_{3F}$ the tag has coordinate
$t=\sqrt{3F}\,v/u$. Identifying three spinors therefore gives
exactly the planar substitution,
\[
 (B_N\psi)(\mathbf z;t)=\sqrt{\binom N3}\,
       \psi(\mathbf z,t/\sqrt3,t/\sqrt3,t/\sqrt3).
\]
Let $W_F^\dagger$ denote this evaluation on a single labeled triple
without the counting factor. The adjoint is sensitive to the
monomial norms. Indeed, a monomial of total degree $p$ evaluates to
$3^{-p/2}t^p$. Multiplying this coefficient by the ratio of the
squared output and input norms gives
\begin{equation}\label{spin-reconstruct}
 W_F t^p=
 \frac{3^{p/2}}{\binom{3F}p}
 \sum_{a_1+a_2+a_3=p}
       \prod_{\nu=1}^3\binom F{a_\nu}z_\nu^{a_\nu}.
\end{equation}
The sum of the binomial products is $\binom{3F}p$, so
$W_F^\dagger W_F=I$. Identifying the spinors commutes with rotating
all of them, and the representations are unitary. Hence $W_F$
intertwines rotations and includes $\mathcal V_{3F}$ isometrically as the
unique copy of spin $3F/2$. The triple projector is $W_FW_F^\dagger$.
Summing the reconstructions over triples and dividing by
$\sqrt{\binom N3}$ gives $B_N^\dagger$. In particular,
$B_N^\dagger B_N=H_{N,F}$, and the marked expressions for $h$ and
$v$ are unchanged. For each fixed $p$ the multinomial theorem gives
\[
 \lim_{F\to\infty} W_F t^p
       =\left(\frac{z_1+z_2+z_3}{\sqrt3}\right)^p .
\]

\subsection{Spin channels and the exchange of one or two spectators}

In $\mathcal V_A\otimes \mathcal V_B$ we call $l$ the deficit of the summand
$\mathcal V_{A+B-2l}$, $0\le l\le\min(A,B)$. At each vertex of a coupling
tree the deficit replaces the corresponding relative degree in
Eq.~\eqref{jac}. Thus the pair of spectators is first coupled at
deficit $2j$, its spin is coupled to the tag at deficit $n-2j$,
and the third spectator is added at deficit $m-n$. The two-body
exchange parity is $(-1)^{2j}=1$ for this pair. At total deficit
$m$, trace over the final spin multiplet, keeping the matrix on
the different ways of reaching it. With the same factor $\binom Mb$
as on the plane this defines $S_q,Y_n,U_m$ on the sphere. We
extend these matrices by zero on forbidden labels. As before,
$T_n=(Y_n)_{00}$ and $Z_m$ is the weight with the three spectators
in their maximal spin and total deficit $m$ against the tag.

For the square itself we can evaluate the exchange without any
recoupling sums. Suppose $b=1$ or $2$ spectators are exchanged
with members of the marked triple. The outgoing block has maximal
spin $bF/2$, and upon re-extraction only the same spin of the
incoming block can contribute. Use the unscaled spinor ratios
$x$ for this block and $s$ for the tag. On $\mathcal V_{bF}\otimes \mathcal V_{3F}$
the exchange followed by projection commutes with rotations.
Every summand occurs once, so we may find its eigenvalue on the
highest-weight polynomial $(x-s)^q$ of deficit $q$. Indeed, the
total raising operator in these variables is $\partial_x+\partial_s$.
Evaluate the result at $s=0$. The old spectator argument is now
zero, leaving $(-s)^q$ to be reconstructed in the old tag. Of the
three arguments in Eq.~\eqref{spin-reconstruct}, $b$ have spinor
ratio $x$ and the rest have ratio zero. Only powers assigned to
those $b$ arguments survive. In unscaled coordinates the sum of
their weights is $\binom{bF}q/\binom{3F}q$. Comparing with $x^q$
gives the exact exchange coefficient
\begin{equation}\label{spin-exact}
 \ell^{(F)}_{bq}=(-1)^q\frac{\binom{bF}q}{\binom{3F}q},\qquad
 |\ell^{(F)}_{bq}|\le (b/3)^q,\qquad
 \lim_{F\to\infty}\ell^{(F)}_{bq}=(-b/3)^q
\end{equation}
for fixed $q$ in the limit. The inequality follows factor by factor.
After projecting a disjoint spectator triple onto maximal spin,
the two spin-$3F/2$ factors are interchangeable by Bose symmetry.
Thus $\sum_m Z_m=v$ and $Z_m=0$ for odd $m$, and Eq.~\eqref{sq}
becomes
\begin{equation}\label{spin-square}
 \leg f{\overline H f}=h+v+
 3\sum_{q=0}^{F}\ell^{(F)}_{1q}S_q+
 3\sum_{n=0}^{2F}\ell^{(F)}_{2n}T_n .
\end{equation}

\medskip
\noindent\emph{Phases and the fixed-degree limit.}
For two factors ordered as in Eq.~\eqref{jac}, let
$\sum_{i=0}^l c_i\ket i_A\ket{l-i}_B$ be their normalized highest
vector at deficit $l$, with $c_0>0$. The raising operator gives
\[
 \frac{c_{i+1}}{c_i}
   =-\sqrt{\frac{(l-i)(B-l+i+1)}{(i+1)(A-i)}} .
\]
For $A=aF+O(1)$, $B=bF+O(1)$ and fixed $l$, these ratios tend to
those of the normalized $l$th power of the relative coordinate
in Eq.~\eqref{jac}. Acting on level $r$ of the new multiplet with
the total lowering operator and dividing by
$\sqrt{(r+1)(A+B-2l-r)}$ adds one normalized center excitation in
the limit. Iterating at fixed levels proves convergence of every
fixed-degree change of coupling basis, including the matrix of
each permutation and the contraction vector in Eq.~\eqref{vecz}.
Within the internal pair the choice of sign is immaterial for even
powers.

The symmetric four-particle space has just one vector up to scale
one level below the top. It is obtained by lowering the top state,
so there is no spin-$2F-1$ multiplet. Since extraction intertwines
rotations, the marked triple and any one spectator have no
component of deficit one. Changing coupling order gives the
corresponding null rows in $Y_n$ and $U_m$. Together with invariance
under permutations of the spectators and the parity of $Z_m$, this
gives all of Lemma~\ref{null} in the fixed-degree limit.

\subsection{Uniform bounds on the densities}

Write $\mu$ for normalized area measure, $P_A(x)$ for the
projector onto the coherent state in $\mathcal V_A$ at $x$, and
$d(x,y)=\sin(\angle(x,y)/2)$ for half the chordal distance. The
rotation average of $P_A(x)$ is scalar on the irreducible spin
space and has trace one. Hence $(A+1)\int P_A(x)\dd\mu(x)=I$.
About a pole $o$, the variable $u=d(x,o)^2$ is uniform on $[0,1]$
under $\mu$. Expanding the coherent spinor power gives the radial
probability density for the coherent measurement on $\ket l_A$,
\begin{equation}\label{beta}
  (A+1)\binom Al u^l(1-u)^{A-l},\qquad
  \mathbb E[u]=\frac{l+1}{A+2}.
\end{equation}

\begin{lemma}\label{poly}
There are constants $c_b'$ independent of $F\ge1$ and $N$ such that
\[
 \Tr\rho_m^{(b)}\le c_b'(m+1)^{b+1}W,\qquad b=1,2,3 .
\]
\end{lemma}
\begin{proof}
Let $Q_{A,m}(o)$ project onto the levels $l\le m$ about $o$.
Integration over the azimuth makes the cap measurement diagonal.
For each $l\le m$, Markov's inequality applied to Eq.~\eqref{beta}
puts at least half the probability in the cap below. Consequently
\[
 Q_{A,m}(o)\preceq
 2(A+1)\int_{d(x,o)^2\le 2(m+1)/(A+2)}
                P_A(x)\dd\mu(x).
\]
Every highest vector of deficit $m$ in the tag and $b$ spectators
has individual levels summing to $m$. The product
$Q_{F,m}(o)^{\otimes b}\otimes Q_{3F,m}(o)$ therefore dominates the
projection onto the span of all these highest vectors. The rotation
average of the latter projection is the full deficit-$m$ projection
divided by $(3+b)F-2m+1$, since it includes one highest vector
per copy of this spin.

Apply the cap estimate only to the spectator factors. For any fixed
spectator positions, the contraction estimate with constant $K_b$
in the proof of Lemma~\ref{poisson} bounds their joint coherent test,
including $\binom Mb$, by $K_b(I+V)$ in expectation on the symmetric
spectator space. This step uses only the occupation bound for a
coherent triple and holds at finite flux. It remains valid with
the positive operator $Q_{3F,m}(o)$ on the tag, by conditioning on
each vector in its range. The bound is independent of the spectator
positions, so each cap integral now contributes at most $4(m+1)$.
Finally the rotation average of the tag projection is at most
$(m+1)I/(3F+1)$ by its trace. Multiplying by the spin dimension
above proves the estimate.
\end{proof}

\subsection{Decay of the exchanges in the auxiliary squares}

Equation~\eqref{spin-exact} controls the two sums in
Eq.~\eqref{spin-square}. The insertions used in the Gram matrices
also exchange blocks in excited channels. The following estimate
allows for a fixed number of such excitations.

\begin{lemma}\label{exp}
Consider three factors $\mathcal V_{A_i}$ with $cF\le A_i\le CF$ for fixed
$c,C>0$. Let two unit vectors have total deficit $m$. Suppose one
is supported on deficits at most $k$ of the pair $(1,2)$, the
other on deficits at most $k$ of $(1,3)$. Their overlap is at most
$C_k\exp(-c_km)$ in modulus, where $C_k,c_k>0$ depend only on
$k,c,C$.
\end{lemma}
\begin{proof}
Measure the three coherent positions $x_i$. In the first vector,
\[
 \Pr\{d(x_1,x_2)>r\}\le C_k\exp(-c_k F r^2).
\]
The event operator commutes with pair rotations and is scalar in
each pair spin, which occurs only once. We can thus test it on a
pair highest vector of deficit at most $k$. Each marginal is a
mixture of levels $l\le k$ about the same pole. For $A\ge 2k$ the
tail of Eq.~\eqref{beta} above $r^2/4$ is bounded by integrating a
constant times $(Au)^l\exp(-Au/2)A\dd u$ there. The remaining
bounded labels can be included by increasing the constant. The
triangle inequality proves the claim. The second vector has the
same bound for the pair $(1,3)$.

We next show that in \emph{any} vector of deficit $m\ge1$ both
pairs are unlikely to be close. Take $r^2=\epsilon m/F$ with
$\epsilon>0$ sufficiently small that $2r\le1$, using
$m\le 3CF/2$. When both distances are at most $r$, all three points
lie within $2r$ of every pole in a cap of radius $r$ about $x_1$.
This cap has measure $r^2$. The joint event operator is thus
bounded by $r^{-2}$ times the rotation average of the product of
the three radius-$2r$ cap measurements.

At a fixed pole the cap eigenvalue at level $l$ equals
$\Pr\{\mathrm{Bin}(A+1,4r^2)\ge l+1\}$, as follows by
differentiating the binomial tail and using Eq.~\eqref{beta}.
The exponential moment at one bounds it by
$\exp[4(\e-1)(A+1)r^2-l-1]$. By choosing $\epsilon$ smaller if
necessary, the product on total level $L$ is at most
$\exp(m/2-L)$. The deficit-$m$ sector has only levels $L\ge m$.
The trace of the compressed product is consequently at most
\[
 \sum_{L\ge m}\binom{L+2}2\exp(m/2-L)
          \le C'(m+1)^2\exp(-m/2).
\]
After averaging, the compression is the identity on the spin
factor times a positive matrix on the multiplicity space. Its norm
is at most the preceding trace divided by $\sum_i A_i-2m+1$.
For $m\le\sum_i A_i/4$ this dimension is at least a constant times
$F$. Otherwise $F/m$ is bounded. In either case, multiplication by
$r^{-2}=F/(\epsilon m)$ leaves exponential decay in $m$.

Split the coherent resolution of the identity into the event that
the first pair is far, the remaining event on which the second pair
is far, and the event on which both are close. Cauchy--Schwarz for
each positive event operator bounds its matrix element by the
geometric mean of the two event probabilities. On each event at
least one probability is exponentially small. This proves the
lemma, enlarging the constant for $m=0$.
\end{proof}

\subsection{Taking the limit of the Gram matrices}

Consider a sequence $F\to\infty$ with $N$ allowed to vary
arbitrarily. A vector with $W=0$ has vanishing marked amplitude, so
we may rescale each remaining vector to $W=1$. Lemma~\ref{poly}
and positivity bound every matrix entry at each fixed deficit.
By a diagonal subsequence we may suppose that $h,v$ and every
fixed block converge. In the rest of this section, the same
letters denote their limits when no flux is specified. We have
\begin{equation}\label{spin-mass}
 h+v=1,\qquad \sum_m Z_m\le v .
\end{equation}
Indeed, each finite partial sum is bounded by $v$ before taking
the limit. Weight may escape to arbitrarily high deficits.
Throughout we keep the limiting $v$ in its own right.

The sums in Eq.~\eqref{spin-square} now converge to those in
Eq.~\eqref{sq} by Eq.~\eqref{spin-exact} and Lemma~\ref{poly}.
To obtain the other squares we must first implement a change in
relative degree by a spin intertwiner. For example, extracting at
deficit $i$ in $\mathcal G_d$ produces $\mathcal V_{4F-2i}$. In returning
a spectator at deficit $i+d$, the new tag must have label $3F+2d$,
since $(3F+2d)+F-2(i+d)=4F-2i$. The analogous choices for all
tests are as follows. Entries in the middle columns denote spin
labels, twice the spins.
\begin{center}
\small
\begin{tabular}{@{}llll@{}}
\toprule
Test & Label to split & New tag & Deficit at splitting\\
\midrule
$\mathcal G_d$ & $4F-2i$ & $3F+2d$ & $i+d$\\
$\mathcal K_d$ & $5F-2n$ & $4F+2d$ & $n+d$\\
$X_k$ & $3F$ & $2F+2k$ & $k$\\
$\mathcal X_k$ & $3F$ & $F+2k$ & $k-2i$ against a pair of deficit $2i$\\
\bottomrule
\end{tabular}
\end{center}
In the second row we first extract in channel $(n,j)$, and the
appended single extraction at deficit $-d$, when used, has exactly
the required tag. In the first row the extra column occurs at $d=0$.
For the fixed indices of the tests all indicated splittings exist
once $F$ is large enough. We use isometric embeddings with the
phases specified above, and the same counting factors as on the
plane. Equation~\eqref{count} is unchanged. Equivariance forces
the total spin in the two input amplitudes to agree, so only
diagonal blocks in the total deficit enter. At fixed degrees the
resulting Gram entries therefore tend term by term to those of
Eqs.~\eqref{g}, \eqref{k}, \eqref{singinsert} and \eqref{x}.

For clarity we list the three blocks to which Lemma~\ref{exp}
applies in the infinite sums. The first block is shared, and the
other two are exchanged. Its label and theirs are given to leading
order in units of $F$.
\begin{center}
\small
\begin{tabular}{@{}llll@{}}
\toprule
Exchange & Labels divided by $F$, in the limit & Total deficit & Pair deficits\\
\midrule
$\mathcal G_d$ & $3,1,1$ & $n+d$ & $i+d,j+d$\\
$\mathcal K_d$ & $4,1,1$ & $m+d$ & $n+d,n'+d$\\
$X_k$ & $2,1,1$ & $q+k$ & $k,k$\\
$\mathcal X_k$, one slot & $2,1,1$ & $q+l$ & $l,l$\\
$\mathcal X_k$, both slots & $1,2,2$ & $n+k-2i-2j$ & $k-2i,k-2j$\\
\bottomrule
\end{tabular}
\end{center}
For one exchanged slot in $\mathcal X_k$ couple the unit tag
and the shared spectator first at deficit $k-l$. For two exchanged
slots the two pairs have labels $2F-4i$ and $2F-4j$, accounting
for the two subtractions in the total deficit. In each row the
pair deficits stay bounded, whereas the total deficit grows with
the summation index. All other changes of basis or compressions
have norm at most one. Lemmas~\ref{exp} and~\ref{poly} thus give
summable majorants independent of $N,F$. The limiting Gram
matrices are positive.

\subsection{The occupation and trace tests in the limit}

\medskip
\noindent\emph{Orbitals about one pole.}
Condition the tag on level $p$ about a pole and the maximal spin
of $b$ spectators on level $i$ at the same pole. Average over
rotations with normalized Haar measure times $3F+1$. The
coefficient of the weight at deficit $j$ is the squared coupling
amplitude of levels $(p,i)$ onto that deficit times
\begin{equation}\label{spin-ratio}
 \frac{3F+1}{(3+b)F-2j+1}.
\end{equation}
Indeed the rotation average of the projected rank-one test is its
trace divided by the dimension of that multiplet, with the overall
factor $3F+1$ chosen so the tag alone resolves the identity.
Only $j\le p+i$ contribute. Taking the limit gives
Eq.~\eqref{adjtest}, including the common-orbital tests of
Eq.~\eqref{scalar} at $i=0$.

For Lemma~\ref{near}, the level-one maximal-spin pair and triple
have exactly the planar coefficients by a single total lowering.
At level two, distributing the two lowerings over the three slots
gives the contraction
\[
 Q_{2,F}=\alpha_F a_0^2a_2+\beta_F a_0a_1^2,\qquad
 \alpha_F=\frac3{\sqrt6}\sqrt{\frac{\binom F2}{\binom{3F}2}},
 \qquad \beta_F=\frac{3F}{\sqrt{6\binom{3F}2}} .
\]
Projecting onto zero output occupation of orbital zero as before
gives
\[
 \norm{a_0a_1^2 P_1g}\le
 \sqrt2\,\frac{\alpha_F}{\beta_F}\sqrt{A_2}
       +\frac1{\beta_F}\norm{Q_{2,F}g}.
\]
The two coefficients tend to $1$ and $\sqrt3$. Applying the same
quadratic bound as in Lemma~\ref{near} before averaging yields
Eqs.~\eqref{short} and~\eqref{long} for the limiting integrated
forms. The averages multiplying these coefficients involve only
finitely many deficits and are bounded by Lemma~\ref{poly}.

\medskip
\noindent\emph{Separated points.}
For each of the $b+1$ slots of label $A$, choose the normalized
coherent spinor power proportional to
$(1,\lambda/\sqrt A)^{\otimes A}$, with an independently prescribed
$\lambda\in\C$. Its coefficients at fixed levels tend to those of
$\ket\lambda$, and the expected level is bounded by $|\lambda|^2$,
so the squared norm in the omitted levels tends uniformly to zero
as the level cutoff increases. Rotate the entire product and
average with factor $3F+1$. By the pointwise contraction bound in
Lemma~\ref{poisson} and the tag resolution the result on our
marked data is at most $K_b W$.

At each deficit $m$, averaging the product projector gives its
block traced over the spin factor times Eq.~\eqref{spin-ratio}
with $j=m$, acting on the multiplicities. This is a positive test,
so we may keep only finitely many blocks for a lower bound.
The coherent tail bound and coupling convergence give, on every
such block, $3/(3+b)$ times the limiting relative coherent
projector compressed to that degree. The center coherent state
has trace one. Every choice of relative amplitudes is possible
by inverting the Jacobi transformation. Average on their complex
sphere of squared radius $r$, then increase the block cutoff by
monotone convergence. This gives Eq.~\eqref{poisson-eq} for the
limiting densities, without requiring convergence of their total
traces.

For Lemma~\ref{seplemma} retain the overlap modulus in the
two-orbital estimate before averaging. Each such modulus converges
to its oscillator value. If three limiting moduli are all strictly
less than $1/d$, the finite-spin orbitals satisfy the same
inequalities for all sufficiently large $F$ at this configuration.
The orthogonal completion with three empty modes then applies
unchanged. Thus the improved bounds hold pointwise for the
limiting tests on finite sets of blocks. Integrating over the same
disjoint subsets as in Lemma~\ref{seplemma} and using monotone
convergence proves the asserted refinements.

\medskip
\noindent\emph{Displaced occupations for the two-channel reduction.}
For completeness we also pass the separate analytic comparison of
Appendix~\ref{old} to the limit. Keep the tag at the pole and take
all $b$ spectators at spinor ratio $\xi/\sqrt F$, before rotating
the product. Their total spin is maximal. At deficit $j$ the test
coefficient is Eq.~\eqref{spin-ratio} times the probability of this
deficit in the product. The spectator center level is binomial
with parameters $bF,|\xi|^2/(F+|\xi|^2)$, with limiting coherent
amplitude $\sqrt b\,\xi$. Thus the probability tends to
$\pi_j(3b|\xi|^2/(3+b))$. Since the level is at least $j$ on this
block, its exponential moment with base two bounds the probability
by $\exp(b|\xi|^2)2^{-j}$. The dimension ratio is at most a constant
times $j+1$, by separating $j\le(3+b)F/4$ from larger $j$.
Lemma~\ref{poly} now permits the limit in the entire sum for each
fixed $\xi$. This proves Eq.~\eqref{occav} and the corresponding
occupation bounds for the limiting totals. The radius average
giving Eq.~\eqref{rem} is taken afterwards.

In Lemma~\ref{pay3} use $|\xi|^2=15/4$ and the factor $4F+1$
in the rotation average. The integrated occupation at the pole is
exactly $S_0$, since the tag and the first spectator have maximal
joint spin. The two integrated triple bounds tend to upper bounds
$2v/3$ and $v/8$ by the preceding calculation and
Eq.~\eqref{spin-mass}. The orbital overlap tends to $\exp(-15/8)$,
giving the same commutator estimate $3S_0+.59v$. For a lower bound
keep only deficit three in coupling the last spectator to the
spin of label $4F$. The coefficient tends to $(4/5)\pi_3(3)$,
and the null row gives the same ordered-pair factor $27$ as in
Eq.~\eqref{low3}. This proves Lemma~\ref{pay3} in the limit and
hence the scalar comparison with $\mathcal L$.

\subsection{The strict margins}

The limiting data satisfy every hypothesis of
Proposition~\ref{abstract}. If Eq.~\eqref{eq:main} failed at
arbitrarily large flux, we could choose the above sequence from
violating vectors. The limit of Eq.~\eqref{spin-square} would
then be at most $(2/15)h+(9/125)v$. Equation~\eqref{directest}
instead puts it at least as high as $.13340h+.07210v$. Since
\[
 .13340>2/15,\qquad .07210>9/125,\qquad h+v=1,
\]
the contradiction persists even if $h=0$ or $v=0$. This is the
reason for retaining a positive coefficient of the disjoint
interaction and normalizing by $W$. The flux threshold obtained
this way is independent of $N$.

For the separate two-channel assertion, evaluate the scalar
formulas for $\mathcal L$ in Eq.~\eqref{margin} on the spherical
totals. Their coefficients decay exponentially up to polynomial
factors, so Lemma~\ref{poly} again gives convergence. A violation of
$\mathcal L\ge .0155h+v/30$ at arbitrarily large flux would
contradict Eq.~\eqref{abstractineq}, since $.01556>.0155$ and
$.03352>1/30$.

\section{A lower bound at fixed flux}\label{small}

The large-flux argument leaves finitely many fluxes untreated
without giving their number. At each fixed $F$ we can bound the
particle numbers that require a finite-dimensional calculation.
Let $\widehat n_x$ count particles in the coherent orbital at $x$
in the \emph{original} system. The coherent triple resolves the
maximal-spin projection, and the one-particle coherent states
resolve the identity. Thus
\begin{equation}\label{spin-large-N}
 H_{N,F}=(3F+1)\int\binom{\widehat n_x}3\dd\mu(x)
 \succeq (3F+1)\left(\frac N{F+1}-2\right)I ,
\end{equation}
where we used $\binom l3\ge l-2$ pointwise. The right side is at
least $I$ when $N\ge 2F+3$. For $3\le N\le2F+2$ only finitely many matrices remain at
fixed $F$, each with a smallest positive eigenvalue. This
already proves strict positivity of the infimum over all fluxes
and all $N\ge3$.

An explicit estimate at each $F\ge1$ follows from the same
reconstruction. Define
\[
 D_F=\mathop{\rm lcm}_{0\le j\le3F}\binom{3F}j,\qquad
 C_F=\binom{2F+2}3,\qquad d_F=\binom{3F+2}F .
\]
By Eq.~\eqref{spin-reconstruct}, projecting any triple monomial
of total degree $p$ gives
\[
 \binom{3F}p^{-1}[s^p]\prod_{\nu=1}^3(1+s z_\nu)^F.
\]
The factors $3^{\pm p/2}$ from reconstruction and evaluation
cancel. Thus $D_F H_{N,F}$ has integral entries in the basis of
sums of distinct monomials in each permutation orbit. For $3\le N\le2F+2$ its dimension is $\binom{N+F}F\le d_F$, and its eigenvalues are at most $D_F C_F$.
There is a positive eigenvalue on the coherent condensate.
The product of all nonzero eigenvalues is the absolute value of
the last nonzero coefficient of the characteristic polynomial,
an integer at least one. Bounding all but the smallest of these
eigenvalues from above and including Eq.~\eqref{spin-large-N} gives
\begin{equation}\label{spin-fixed}
 \inf_{N\ge3}\Delta(H_{N,F})\ge D_F^{-1}(D_F C_F)^{1-d_F}.
\end{equation}
The right side tends to zero as $F\to\infty$.

For $F=0,1$ every symmetric triple has maximal spin and
$H_{N,F}=\binom N3 I$. At $F=2$ the symmetric cube of spin one
contains spins three and one, by counting weights. On this space
$P_I=(\mathbf J_I^2-2)/10$. Each pair belongs to $N-2$ triples,
so expansion of the angular momentum square gives
\[
 H_{N,2}=\frac{N-2}{10}
    \left(\mathbf J_{\rm tot}^2+\frac{2N(N-4)}3\right).
\]
For $N=4$ the allowed spins are $4,2,0$, giving gap $6/5$.
For $N\ge5$ the constant term alone is at least one, while
$N=3$ gives a single projector. Hence the infimum over particle
number equals one for each of $F=0,1,2$.

\topic{A bounded penalty in each coherent orbital}
There is a further use for the term proportional to $D$ in
Eq.~\eqref{eq:main}. In Eq.~\eqref{spin-large-N} a coherent orbital
occupied by $l$ particles contributes $\binom l3$ to the integrand.
Suppose we count it just once whenever $l\ge3$. More precisely, put
\[
 h_x=\binom{\widehat n_x}3,\qquad
 q_x=\mathbf 1_{\{\widehat n_x\ge3\}},\qquad
 K_{N,F}=\int q_x\dd\nu_F(x),\qquad
 \dd\nu_F=(3F+1)\dd\mu .
\]
Clearly $K=K_{N,F}$ and $H=H_{N,F}$ have the same zero modes.
On the other hand, the immediate comparison $K\preceq H$ goes
in the wrong direction for obtaining a lower bound on the gap
of $K$. We show that
\[
 \Delta(K_{N,F})\ge\frac1{75}
 \qquad(N\ge3,\ F\ge\max\{2,F_0\}) .
\]

Let $H^{(6)}$ be the sum of the maximal-spin projectors on all
unordered sets of six particles. Six particles of maximal total
spin have maximal spin in each of the two triples into which we
may partition them. Counting both orders in Eq.~\eqref{HD} thus
gives $D\succeq20H^{(6)}$. For integer $l\ge0$ we have
$\binom l3^2\le10\binom l3+200\binom l6$, since the difference
between the right and left sides is
$\frac32\binom l3(l-2)(l-5)(l-6)$. Using the coherent-state
resolution $H^{(6)}=(6F+1)\int\binom{\widehat n_x}6\dd\mu(x)$,
we obtain
\[
 \int h_x^2\dd\nu_F(x)
 \preceq 10H+10\frac{3F+1}{6F+1}D
 \preceq 75H^2 ,
\]
where the last inequality follows from Eq.~\eqref{eq:main} and
$10(3F+1)/(6F+1)\le70/13<27/5$ for $F\ge2$.
Now let $u=H\psi$. Since $q_xh_x=h_x$, the Cauchy--Schwarz
inequality gives
\[
 \norm u^4
 =\left|\int\leg{q_xu}{h_x\psi}\dd\nu_F(x)\right|^2
 \le \leg u{Ku}\int\norm{h_x\psi}^2\dd\nu_F(x)
 \le 75\leg u{Ku}\norm u^2 .
\]
At fixed $N$ and $F$, $u$ ranges over the orthogonal complement
of the common zero-mode space, proving the claim.

As in Eq.~\eqref{allflux}, we also have
$\inf_{F\ge0,\,N\ge3}\Delta(K_{N,F})>0$. Indeed,
$q_x\succeq(\widehat n_x-2)/(N-2)$ on the $N$-particle space,
so that
\[
 K_{N,F}\succeq\frac{3F+1}{N-2}
       \left(\frac N{F+1}-2\right)I\succeq I
       \qquad\text{for }N\ge3(F+1).
\]
For the finitely many fluxes left untreated by the large-flux
estimate this again leaves only finitely many matrices.

\section{Discussion and Conclusion}\label{discussion}
In this work, we developed the spectator-oscillator formalism
for proving spectral gaps of fractional quantum Hall parent
Hamiltonians and applied it to the bosonic Moore--Read problem.
One advantage of this formalism is that it allows us
to dispense with any explicit knowledge of the zero-mode space,
whose dimension may grow quite rapidly with particle number.
The price we pay is a restriction on the allowed states of the
spectators, reflecting the permutation symmetry of the original
many-body wave function. As we have seen, however, even partial
knowledge of these restrictions can be put to considerable use. In particular, by adding suitable positive operators that
annihilate all physical spectator states, we may arrive at
an ``unconstrained'' version of the gap problem on the entire
auxiliary Hilbert space. An attractive feature of this
procedure is that it need not introduce higher-order
interactions among the spectators, as illustrated by
Eq.~\eqref{completion}.
Moreover, the number of spectators involved in any one exchange
is determined by the order of the interaction, independently of
the total number of particles. The elementary exchange operators
can thus be studied once and for all, with the help of a small
number of harmonic oscillators.

In the bosonic Laughlin problem every overlap of two distinct,
nondisjoint interactions brings in just one spectator. In the
Moore--Read problem the exchange of two spectators has a simple
spectrum as well. The difficulty lies in using the spectrum after
summing over pairs. The contact fraction in Eq.~\eqref{fiveprice}
already indicates how much freedom can remain at degree five after
all four-particle constraints used here have been imposed.

Although we have focused here on the mathematics of the
spectral gap problem, the developments presented in this work
immediately open the door to a rigorous investigation of a
number of fundamental physical questions. Among these, we
find the question of screening in the Moore--Read state
particularly intriguing. In this connection, we already
benefit from having proved considerably more than a spectral
gap. As shown at the end of Sec.~\ref{small}, the $D$ term
in Eq.~\eqref{eq:main} allows us to work with bounded penalties
in the coherent orbitals while retaining a uniform gap.
This removes one obstacle to inferring exponential decay of
correlations from the gap.

For example, in the unique ground state at $F=N-2$ for even $N$,
fixing two particles at $x$ inserts two flux quanta at $x$ into the
state of the remaining particles, by the spherical counterpart of
Eq.~\eqref{pfpair}. The density deficit relative to the original
state integrates to two. Whether it remains localized near $x$ as
the sphere grows is thus a question about the normally ordered
correlation between the pair density at $x$ and the
particle density elsewhere on the sphere.

Screening plays a central role in the derivation of non-Abelian
braiding statistics~\cite{Read2009,Bonderson2011}. It is invoked
to argue that the conformal blocks for well-separated quasiholes
become orthogonal with equal, position-independent norms, a key
step in identifying the non-Abelian part of adiabatic transport
with their monodromy. The insertion considered above carries no
neutral Ising field and probes only the charge sector. 
In this connection, it is particularly encouraging that
in the Abelian case of the $\nu=1/3$ Laughlin state,
Peng~\cite{Peng2026} and Goel~\cite{Goel2026Surfaces}
have recently reported derivations of the fractional
charge and exchange statistics of quasiholes without
invoking a plasma screening assumption.
We intend
to return to screening in separate work.

We emphasize again that, although we have deferred publication
of our work on the Laughlin gap problem to a forthcoming
paper~\cite{SeidelTangForthcoming}, the spectator-oscillator
formalism can also be gainfully employed in the very problem
for which it was originally developed. Specifically, we have
established the following new results and improvements on
previously known bounds, the proofs of which have already
been made publicly available.
We have realized our original ambition of obtaining proofs
of a uniform spectral gap on the plane that can be checked
by hand, for both bosonic and fermionic Laughlin
states~\cite{SeidelTangLaughlin02Draft,
SeidelTangLaughlin03Draft}.
With computer assistance, we
have been able to show that more than half of the two-particle
gap for bosons and more than $6/25$ thereof for fermions
survive at arbitrary particle number, both on the plane and
on sufficiently large spheres~\cite{SeidelTangLaughlin02Draft,
SeidelTangLaughlin04Draft,SeidelTangLaughlin05Draft}.
Of particular interest to us is that, for both statistics,
we have established a positive spectral gap on the infinite
cylinder at every circumference, uniformly in particle
number~\cite{SeidelTangLaughlin06Draft,
SeidelTangSpectatorArchive2026}. Here, too, proofs that can
be checked by hand are available for both statistics.

Let us finally comment on the fermionic Moore--Read problem.
For bosons the parity of $n$ fixes the sign of each nonzero
pair term in Eq.~\eqref{sq}. We used off-diagonal entries of
$Y_n$ in Eq.~\eqref{exampleminor} to \emph{estimate} such a
term. For fermions an off-diagonal entry occurs in the
\emph{exchange itself}. Indeed, the three-particle Vandermonde
leaves the outgoing pair in a coherent superposition of relative
angular momenta one and three. Turning the relative coordinate
of two spectators through a right angle, keeping their COM
fixed, can now reverse the sign of the exchange while leaving
all joint occupation weights unchanged. We give an explicit
five-particle example in Appendix~\ref{fivefermion}.

On the other hand, Fermi statistics also gives us additional
means of controlling such correlations. After removing a
spectator, we may attempt to create a particle in a specified
orbital. The squared norm of the resulting state measures
the vacancy of this orbital in the state left behind.
Taking linear combinations of such processes before squaring
gives access to off-diagonal elements of the two-spectator
density matrix through the canonical anticommutation relations.
This observation plays an important role in our proof of the
fermionic gap~\cite{SeidelTangFermionicMR}. The proof also
makes use of a computer-assisted verification of a local
operator inequality involving eighteen orbitals, without
imposing any corresponding orbital cutoff on the original
many-body problem.
The resulting lower bound of $1/100$ on the spectral gap
of the fermionic Moore--Read parent Hamiltonian on the plane
is uniform in both particle number and angular momentum.

\begin{acknowledgments}
We acknowledge the use of AI tools in developing the mathematical
arguments, searching for certificates, writing and checking code,
and preparing this manuscript. The accompanying research archive
records the provenance of the two proofs and their verification
materials~\cite{SeidelTangMRArchive2026}.

A.S.\ would like to thank E.~Khalaf, S.~Warzel,
B.~Nachtergaele, A.~Young, G.~Ortiz, and Z.~Nussinov
for insightful discussions over the years.
\end{acknowledgments}

\section*{Data availability}
The \href{https://github.com/aseidelusa/bosonic-moore-read-gap/tree/v0.1}{versioned
repository} and its archived release~\cite{SeidelTangMRArchive2026}
contain the integer inputs \texttt{square.json} and
\texttt{two-channel.json}, the verifier \texttt{verify.py}, and a
verification transcript. From the directory containing these three
input and program files, run \texttt{python3 verify.py} with Python
3.10 or later. Only the standard library is needed. The verifier
checks the finite arithmetic for both estimates, independently of
the optimization used to obtain the multipliers. The reduction to
these tests, the analytic majorants, and the passage to the sphere
are given in this paper.

\appendix
\section{A sharper bound for separated coherent orbitals}\label{separated}
In Lemma~\ref{poisson} we used the same bound for all relative
configurations. We can improve the average by retaining the
dependence of the bound on the overlaps between orbitals.

\begin{proof}[Proof of Lemma~\ref{seplemma}]
Use the averaging in Lemma~\ref{poisson}. The overlap modulus of coherent orbitals
$i,j$ is $\gamma_{ij}=\exp(-|u_{ij}|^2)$, where $u_{ij}$ is the difference of their
amplitudes divided by $\sqrt2$. This difference is a unit coordinate of the
$b$-dimensional relative space. On its complex sphere of squared radius $r$,
$|u_{ij}|^2/r$ has density $(b-1)(1-t)^{b-2}$ on $0<t<1$. For example, normalize $b$
independent standard complex Gaussians. The squared moduli prior to normalization
are independent exponential variables, so their proportions are uniform on the
simplex.

For $b=2$ keep the overlap in the commutator calculation of Lemma~\ref{poisson}. Use
$l^2\le4+5\binom l3$ and $l\le2+\binom l3$. Thus for each configuration the bound
after division by $2!$ and integration of the mark is at most
$\frac12[(4+2\gamma_{12})h+(5+\gamma_{12})v]$.
The average of $\gamma_{12}$ is at most $1/r$. Multiplication by the inverse center factor $5/3$ proves the first claim.

For $b=3$ call a configuration $d$-separated if every $\gamma_{ij}<1/d$, for $d>2$.
In such a configuration the Gram matrix of the three orbitals lies between
$\lambda_- I$ and $\lambda_+ I$, where $\lambda_\pm=1\pm2/d$. This follows from the
off-diagonal row sums. Let $q$ count particles in their three-dimensional span. The
number operators $n_i$ and the squared product $P^{\dagger}P$ preserve each sector
of $q$. In the sector of a fixed $q$,
\[
 \sum_{i=1}^3 n_i\ \succeq\ \lambda_- q I,\qquad
 \frac13\sum_{i=1}^3 n_i^3\ \succeq\ (\lambda_- q/3)^3 I .
\]
The first inequality follows by summing the one-particle bound over the particles.
Indeed the sum of the three rank-one projections on their span has the same
eigenvalues as the Gram matrix, since these are the two products of the synthesis
map and its adjoint. For the second, take a unit vector, apply scalar Jensen to each
number distribution, and then apply Jensen to the three means. This argument needs
no commutation among the $n_i$.

For the reverse comparison enlarge the one-particle space by three empty modes.
Complete the three vectors $\xi_i/\sqrt{\lambda_+}$ to orthonormal vectors $\eta_i$
by adding components in these modes. The required extra Gram matrix is
$I-(\leg{\xi_i}{\xi_j})_{ij}/\lambda_+\succeq0$. On the original vector tensored
with the auxiliary vacuum, annihilating the $\eta_i$ gives precisely
$\lambda_+^{-3/2}a_3a_2a_1g$, because all auxiliary annihilators kill the vacuum.
The three new numbers commute. Their sum is bounded by the number in the enlarged
span, which is exactly $q$ on the vector with the auxiliary vacuum. The
arithmetic--geometric mean inequality gives
\[
 \norm{a_3a_2a_1g}^2
 \le (\lambda_+ q/3)^3\norm g^2
 \le (\lambda_+/\lambda_-)^3\frac13\sum_i\langle n_i^3\rangle_g .
\]
Summing over $q$ preserves this inequality. Since $l^3\le8+19\binom l3$, after
division by $3!$, integration of the mark and multiplication by $6/3$, the bound on
$d$-separated configurations becomes
\[
 K_d(8h+19v),\qquad K_d=\frac13\left(\frac{d+2}{d-2}\right)^3 .
\]
All occupation inequalities here follow by checking $l\le3$ and taking successive differences above three.

We now average. If $\log d<x<21$ and $r\ge21$, a given pair fails the separation
condition with probability at most $1-(1-x/21)^2$. By the union bound the fraction
of $d$-separated configurations is at least $1-3[1-(1-x/21)^2]$. The following
rational choices suffice.
\[
\begin{array}{c|rrrr}
 d&24&14&10&8\\\hline
 x&3.18&2.64&2.31&2.08\\
 \text{guaranteed fraction}&.160&.293&.376&.435\\
 \text{fraction used }p_d&.160&.133&.083&.059
\end{array}
\]
For the logarithms, $\sum_{j=0}^{15}x^j/j!>d$ in each column. The separation sets
are nested, and the distribution is nonatomic. Starting with the most restrictive
column, select disjoint subsets of the stated fractions. At each step the lower
fraction exceeds or equals the total needed so far. Apply the $K_d$ bound only on
those subsets, and the basic $20(h+v)$ everywhere else. This choice avoids assuming
that both coefficients improve on every subset. The two savings are
\[
 \sum_d p_d(20-8K_d)>5.67,\qquad
 \sum_d p_d(20-19K_d)>1.52 .
\]
In particular they exceed $11/2$ and $1$, proving the lemma.
\end{proof}

\section{The analytic reduction to two channels}\label{old}
This appendix proves $\leg f{\bH f}\ge\mathcal L$ on the plane. It is
independent of the computer-assisted estimate for
$\mathcal L$. To control the large odd degrees we average
occupations at a displacement chosen so their weights have
the same geometric factors as the two exchanges. We then use
the remaining weight at $S_0$ to compensate the negative
coefficient at $T_3$.

\subsection{Displaced occupations}
Write $\ket Z=D(Z)\ket0$, $\dd\mu(Z)=\dd^2Z/\pi$ and let $g_Z$ be the contraction of
$f$ against $\ket{\sqrt3 Z}$ on the mark. Let $a_X$ annihilate the coherent orbital
$\ket X$ of a spectator, $n_X=a_X^{\dagger}a_X$. Write $X=Z+\xi$ and average over
the angle of $\xi$. For $R=3b|\xi|^2/(3+b)$ one obtains
\begin{equation}\label{occav}
 3\operatorname{Av}\!\int\!\leg{g_Z}{\binom{n_X}b g_Z}\dd\mu(Z)
  =\frac3{3+b}\sum_j \pi_j(R)m^{(b)}_j .
\end{equation}
Indeed, the $b$ chosen slots have vacuum internal modes. Their relative coherent
amplitude against the mark is $\sqrt{3b/(3+b)}\,\xi$. The joint center has amplitude
$\sqrt{3+b}\,Z+b\xi/\sqrt{3+b}$. Integrating the center and taking the angular
average proves Eq.~\eqref{occav}. The bound $\sum Z_j=v$ gives at most $v/2$ on the
right for $b=3$. Thus $l\le2+\binom l3$ and $\binom l2\le1+2\binom l3$ bound the
single and pair tests by $2h+v/2$ and $h+v$.
Here we first compare occupations at the \emph{same} $X$ and $Z$.
The radius $R$ depends on $b$, but the bound $v/2$ for the
triple term holds for every displacement.

Average $R$ against the gamma density $\lambda^k R^{k-1}\e^{-\lambda R}/(k-1)!$ for
$\lambda=(1-p)/p$, $0<p<1$. The resulting weights and nonnegative remainders are
\begin{align}
 W_{p,k}(j)&=(1-p)^k\binom{j+k-1}{k-1}p^j,\nonumber\\
 C_1&=2h+v/2-\tfrac34\sum_j W_{1/3,10}(j)S_j,\label{rem}\\
 C_2&=h+v-\tfrac35\sum_j W_{2/3,7}(j)T_j.\nonumber
\end{align}
In particular $\mathcal R\ge0$.

\subsection{Degree three}
\begin{lemma}\label{pay3}
The marked data satisfy $T_3\le .622S_0+.123v$.
\end{lemma}
\begin{proof}
Put $\widetilde Y_n=P_nY_nP_n^{\dagger}$. At degree three the support line of $Y_3$
is spanned by $(1,3\sqrt3)/\sqrt{28}$, since it is killed by the row at $a=1$. The
row at $a=0$ has entries $\sqrt{27/512},\sqrt{225/512}$. Thus
\[
 2(\widetilde Y_3)_{00}=27T_3 .
\]
We want the second coherent orbital to give the largest possible
weight to degree three. Since $\pi_3(r)$ is maximal at $r=3$,
we choose $|\xi|^2=15/4$ and use $\mathcal I$ for
$4\operatorname{Av}\int\cdot\,\dd\mu(Z)$. Couple the mark and the spectator at $Z$,
then the one at $X$. The first relative mode is in the vacuum. The next has squared
displacement $(4/5)|\xi|^2=3$. As in Eq.~\eqref{occav}, now counting ordered pairs,
\begin{equation}\label{low3}
 \mathcal I\norm{a_X a_Zg_Z}^2
 =\tfrac45\sum_n \pi_n(3)\,2(\widetilde Y_n)_{00}
 \ \ge\ \tfrac45\pi_3(3)\,27T_3.
\end{equation}
Moreover
\[
 \mathcal I\langle n_Z\rangle_{g_Z}=S_0,\qquad
 \mathcal I\left\langle\tbinom{n_Z}3\right\rangle_{g_Z}\le \tfrac23v,\qquad
 \mathcal I\left\langle\tbinom{n_X}3\right\rangle_{g_Z}\le v/8 .
\]
For the last inequality the radius is $45/8$ and the largest Poisson weight, at five, is below $3/16$.

Put $L=(n_X-2)_+$ and $E={\bf1}_{n_X\ge3}$. Decompose $a_Z=\alpha a_X+a_\perp$, with
$|\alpha|=\e^{-15/8}<.16$. Direct evaluation on the $n_X$-sectors gives $L a_Z=a_Z
L-\alpha a_X E$. Use $n_X\le2+L$ after annihilating the first particle. Indeed, writing $g=g_Z$, we have
\[
 \norm{a_X a_Zg}^2
 \le 2\leg g{n_Zg}+
       \operatorname{Re}\left(\leg{n_Zg}{Lg}
                   -\alpha\leg{a_Zg}{a_X E g}\right).
\]
We integrate the absolute values of the last two terms. By Cauchy--Schwarz and
\[
 l^2\le2l+3\tbinom l3,\qquad (l-2)_+^2\le\tbinom l3,\qquad
 l{\bf1}_{l\ge3}\le3\tbinom l3,
\]
the left side of Eq.~\eqref{low3} is at most
\[
 2S_0+\sqrt{(2S_0+2v)v/8}+.16\sqrt{3S_0v/8}
 \ \le\ 3S_0+.59v .
\]
Indeed $\sqrt{(S_0+v)v}\le\sqrt{S_0v}+v$ and $.6\sqrt{S_0v}\le S_0+.09v$. Dividing
by the coefficient in Eq.~\eqref{low3} gives the conclusion using $\e^3<20.1$. All
three exponential estimates follow by summing through degree $20$, with error at
most $x^{21}/(21!(1-x/22))$ for $0\le x\le45/8$.
\end{proof}
\subsection{The signs of the other degrees}
By the binomial expansion in Eq.~\eqref{ref}, put
\[
 D_{p,k}(j)=p^k\sum_{a=0}^k\binom ka\binom ja(1-p^{-2})^a,\qquad
 R_p^{j+k}(k,k)=(-p)^j D_{p,k}(j).
\]
Here $\mathsf L_k(j)=2\sum_{a=0}^k\binom ka3^{k-a}4^{-k}D_{1/3,a}(j)$ is a
polynomial, distinct from the matrices $L_n$ of Lemma~\ref{null}.
Use $p_b=b/3$. In $\leg f{\bH f}-\mathcal R$ the coefficients of $h$ and
$v$ are $.074$ and $.815$. The coefficients of $S_j,T_j$ for $b=1,2$ respectively
are
\[
 p_b^j\big(G_b(j)+(-1)^j F_b(j)\big),
\]
with polynomials in $j$ given by
\begin{align*}
 F_1&=3-.24D_{1/3,2}-.115D_{1/3,3}-.023D_{1/3,4}-.218\mathsf L_2-.070\mathsf L_3,\\
 F_2&=3-.218D_{2/3,2}-.070D_{2/3,3},\\
 G_1&=.05\cdot\tfrac34(2/3)^{10}\binom{j+9}9,\qquad
 G_2=.16\cdot\tfrac35(1/3)^7\binom{j+6}6 .
\end{align*}

The positive polynomials $G_b$ have higher degree than $F_b$.
This is the purpose of the two gamma averages. To determine where
they first dominate both signs of $F_b$, we give the finite
comparisons explicitly. The following are lower bounds including $p_b^j$. Degree one is absent by Lemma~\ref{null}.
\begin{center}\small
\setlength{\tabcolsep}{5.2pt}
\begin{tabular}{@{}crrrrrrrr@{}}
\toprule
$j$&0&2&3&4&5&6&7&8\\
\midrule
$b=1$&$2.585$&$.230$&$.0019$&$.0008$&$.0009$&$.0096$&$.0007$&$.003$\\
$b=2$&$2.88$&$1.45$&$-.929$&$.56$&$-.314$&$.168$&$-.073$&$.034$\\
\bottomrule
\end{tabular}
\end{center}
For $b=2$, $9\le j\le21$, the lower bounds in units of $10^{-6}$, in order, are
\[
 118,\ 1864,\ 13069,\ 315,\ 10043,\ 4061,\ 5416,\ 6286,\ 2409,\ 6474,\ 934,\ 5513,\ 345.
\]
To check every remaining degree put $J_1=9,J_2=22$. In the expansion of $G_b\pm F_b$
in $\binom{j-J_b}a$ the first few coefficients exceed the entries in the
corresponding row.
\[
\begin{array}{c|rrrrr}
 &0&1&2&3&4\\\hline
 G_1+F_1&26&6&1&4&4\\
 G_1-F_1&36&50&40&19&6\\
 G_2+F_2&31&8&1.5&.18&\\
 G_2-F_2&1.6&.10&.25&.10&
\end{array}
\]
In fact for a term $\binom{j+c}l$ the coefficient is just $\binom{J_b+c}{l-a}$, with
out-of-range values zero. Beyond the displayed entries only $G_b$ contributes and
its coefficients are nonnegative. Thus $G_b(j)\ge |F_b(j)|$ above the indicated
cutoffs.

Finally Lemma~\ref{pay3} gives $2.585-.929\cdot.622>2$ and $.815-.929\cdot.123>.70$
for the remaining $S_0$ and $v$ coefficients. Inserting the other displayed bounds
gives $\leg f{\bH f}\ge\mathcal L$, as asserted.

\section{Specification of the finite verification}\label{details}
We give the details of the calculation in Proposition~\ref{abstract}.
All weights are supplied as integers in Ref.~\cite{SeidelTangMRArchive2026}.
The formulas here specify what has to be verified independently of the
optimization used to find the weights.
\begin{center}\small
\begin{tabular}{@{}lll@{}}
\toprule
Positive test & Range & Data key\\
\midrule
$\mathcal G_d$ in Eq.~\eqref{g} & $-17\le d\le10$, $i\le17$ & \texttt{g}\\
$\mathcal K_d$ in Eq.~\eqref{k} & $-11\le d\le4$, $n\le11$ & \texttt{h}\\
$\mathcal X_k$ in Eq.~\eqref{x} & $0\le k\le4$ & \texttt{x}\\
$X_k$ in Eq.~\eqref{singinsert} & $0\le k\le6$ & \texttt{sx}\\
Four common-position tests in Eq.~\eqref{scalar} & $0\le p\le85$ & \texttt{scalar}\\
Eqs.~\eqref{short}, \eqref{long} for $k=1,2,3,5,8$ & $0\le p\le83$ & \texttt{mom}\\
\bottomrule
\end{tabular}
\end{center}
For the first three rows divide each stored array by $10^{16}$ and multiply it by
its transpose. Denote the resulting positive matrices by $g_d,k_d,x_k$. Order labels
as in the respective equations, with larger indices last, pair labels in
lexicographic order and any $*$ last. The next three rows store nonnegative
multipliers in units of $10^{-16}$, ordered by test, then degree. Each inequality is
taken as right side minus left side if written with $\le$.

For Eq.~\eqref{abstractineq} use \texttt{two-channel.json}. Initialize $c=1$,
$z'_m=.885$, and $s_j,t_j$ as the coefficients of $S_j,T_j$ in Eq.~\eqref{margin}.
To make the constants transparent, the coefficient of $h$ before subtracting tests
is
\[
 .074+(.24+.115+.023)+(.218+.070)+2(.05)+.16=1 .
\]
The coefficient of $v$ is $.70+.05/2+.16=.885$. The arrays $s,t$ are calculated by
\texttt{base\_s} and \texttt{base\_t} from Eqs.~\eqref{singinsert},
\eqref{pairinsert}, \eqref{rem} and the seven terms of $\mathcal P$, together with
the two negative terms of Eq.~\eqref{margin}.
For Eq.~\eqref{directest} use \texttt{square.json}. Initialize $c=1$, $z'_m=1$,
$s_j=3(-1/3)^j$ and $t_j=3(-2/3)^j$. The rest of the calculation uses the same rules
with $\eta=.080$ instead of $.045$.

\subsection{Collecting the coefficients}
Subtract each scalar test times its multiplier and each Gram test contracted by
trace against its multiplier. Reserve $\eta v$ for the margin,
with $\eta=.045$ for $\mathcal L$ and $\eta=.080$ for $\mathcal Q$.
Replace the remaining bare $v$ term by its coefficient times $\sum Z_m$, which is a
lower bound since that coefficient is positive. Collecting terms gives the lower
bound
\begin{equation}\label{res}
 c h+\eta v+\sum_q s_q S_q+\sum_n\Tr(A_nY_n)
     +\sum_m\Tr\big((B_m+(z'_m-\eta)z_m z_m^{\dagger})U_m\big).
\end{equation}
Here $A_n,B_m$ are residual matrices, distinct from the scalar occupations. In
Eq.~\eqref{core}, $\widehat B_m=B_m+(z^\prime_m-\eta)z_mz_m^\dagger$. Contributions
from the scalar tests are read directly from Eqs.~\eqref{scalar}, \eqref{singinsert}, and~\eqref{adjtest}. For example, write $w$ for the multiplier of Eq.~\eqref{short} and
$a_k$ for those of Eq.~\eqref{long} at one fixed $p$. Put $u=\sum(k+1)a_k/2$,
$r=\sum a_k/k$ and $t=\sum a_k$. The following rows give the coefficients to
subtract. The columns correspond to center levels zero, one and two.
\[
\begin{array}{c|ccc}
   &0&1&2\\ \hline
 A_{p,i}&u&w&21r/40\\
 B_{p,i}&-2u&-w-t&0\\
 C'_{p,i}&3u&w+2t&63r/2
\end{array}
\]
For the Gram tests subtract the direct and appended terms of Eq.~\eqref{g} from
$s,c$, the appended diagonal of Eq.~\eqref{k} from $s$, and the first two terms of
Eq.~\eqref{x} from $c,s$, all contracted with their multipliers.
Start $A_n=t_n e_0e_0^{\dagger}$. For each $d$ subtract the following terms, with labels restricted to those present.
\begin{align*}
 &2P_n^{\dagger}\Big[(g_d)_{ij}R_{1/4}^{n+d}(i+d,j+d)\Big]_{0\le i,j\le n}P_n,\\
 &\Big[(k_d)_{(n,i),(n,j)}\Big]_{ij},\qquad
  L+L^{\dagger},\qquad
 L_{ij}=\sqrt2 P_n(-d,i)(k_d)_{(n,j),*}.
\end{align*}
An absent label gives zero, including for $L$ when the extra column is absent.
Finally subtract, for each $k$, the matrix with entries
\[
 (x_k)_{ij} R_{2/3}^{n+k-2i-2j}(k-2i,k-2j)
\]
on the allowed indices. This is computed by \texttt{pair}. The other residual is
\[
 (B_m)_{(n,i),(n',j)}
 =-3\sum_d (k_d)_{(n,i),(n',j)}
   R_{1/5}^{m+d}(n+d,n'+d).
\]
It is supported on $n,n'\le11$. The routine \texttt{triple} constructs it together with the modifications below.

\subsection{Checking positivity on the allowed subspaces}
The lists in \texttt{weights} store pairs $(r,10^{16}\omega_{b,r})$ for $b=2,3$. All weights are nonnegative. Set
\begin{equation}\label{load}
 \delta_b(m)=10^{-14}+\sum_r\omega_{b,r}\,\pi_m(r)/d_b(m),\qquad
 \Lambda=2^{73}.
\end{equation}
The verifier checks $z'_m>\eta$ for $23\le m\le270$. Above this range $z'_m$ equals
its initial constant. The finite positive definiteness tests are as follows.
\begin{enumerate}
\item For $0\le n\le102$, check $A_n+\Lambda L_n+\delta_2(n)I$.
\item For $0\le m\le22$, check
\[
 B_m+\Lambda\left[\left(\bigoplus_{n=0}^m L_n\right)+I-J_m\right]
   +\delta_3(m)I+\theta_m z_m z_m^{\dagger} ,
\]
where $\theta_m=z'_m-\eta$ for even $m$ and $\theta_m=\Lambda$ for odd $m$. The
direct sum is formed before adding $I-J_m$.
\item For $23\le m\le64$, discard the positive $z_m z_m^{\dagger}$ term and check
$B_m+\Lambda(\bigoplus_{n=0}^{11}L_n)+\delta_3(m)I$ on $n\le11$. The complement and
its cross terms see zero from $B_m$.
\end{enumerate}
Every term multiplied by $\Lambda$ has zero expectation by Lemma~\ref{null}. This
lets us use the original coordinates even when the physical subspace has a
complicated basis. The first check uses 103 matrices of order at most 52 and 2704 pivots. The other two
together use 65 matrices and 2986 pivots. The largest order is
$\sum_{n=0}^{22}(1+\lfloor n/2\rfloor)=144$.

\subsection{Integer arithmetic}
Each interval endpoint is an integer divided by $Q=2^{320}$. Products and rational
quotients are rounded out. For $\sqrt{a/b}$ with $a\ge0,b>0$, the lower numerator is
$\lfloor\sqrt{\lfloor aQ^2/b\rfloor}\rfloor$. Add one for an upper numerator unless
equality holds. The lower approximation to $\exp(-r)$ comes from
$(1-r/2^{96})^{2^{96}}$, rounding each square down. It is used only in the positive
additions of Eq.~\eqref{load}. Their cost is charged in full.

For $p^2=a/b$, put $B=b-a$ and
\[
 f(X)=(aX+B)^j(X-1)^{l-j}=\sum_i d_i X^i .
\]
Substitution in Eq.~\eqref{ref} gives
\[
 R_p^l(i,j)=d_i\sqrt{\frac{\binom lj a^{l-j}B^i}{\binom li a^i B^j b^l}} .
\]
The routine \texttt{poly} takes coefficients in
$(aX+B)(X-1) f'=(alX+B(l-j)-aj)f$, starting with $d_0=(-1)^{l-j}B^j$. It checks exact divisibility.

To test an interval matrix use the lower endpoints in its upper triangle, reflected
symmetrically. Subtract from each diagonal the sum of the interval widths of the
incident off-diagonal entries. The resulting integer matrix is below $Q$ times the
true matrix in quadratic-form order by $2|xy|\le x^2+y^2$. At a positive pivot $p$
subtract $\lfloor v_i v_j/p\rfloor$ from each trailing entry, where $v$ is the
trailing pivot column. With $r$ rows left, also subtract $r$ from every trailing
diagonal. The rounding error has absolute row sums below $r$ before this correction,
so the updated matrix lies below the exact Schur complement. Induction proves strict
positive definiteness if all integer pivots are positive. No floating point
comparison enters this argument.

\subsection{Charging the errors}
By Eq.~\eqref{poisson-eq} the weight terms in Eq.~\eqref{load} cost at most
$(5\sum_r\omega_{2,r}+20\sum_r\omega_{3,r})W$.
The $10^{-14}$ terms are paid only through the checked cutoffs using
Eq.~\eqref{point}. For $q\le270$ charge every negative $s_q$ the amount
$8|s_q|\sqrt{q+1}\,W$ except at $q=1$, which vanishes. For $103\le n\le270$ and
$65\le m\le270$, use Eq.~\eqref{point} times an upper bound on the residual operator
norm. For $B_m$ sum the absolute entries term by term. For $A_n$ use $|t_n|$ plus
the sums of absolute entries in the $x_k$ terms and in the middle matrices of the
$P_n$ congruences, including the factors of two. The columns of $P_n$ are
orthonormal, so these are valid bounds.

\subsection{The infinite tail}
For $0\le i,j\le l$,
\begin{equation}\label{tensor}
 |R_p^l(i,j)|\le\sqrt{\binom li\binom lj}\,p^{l-i-j}.
\end{equation}
Indeed the two normalized monomials are symmetric tensors in two letters. At least
$l-i-j$ slots have the second letter on both sides if this number is positive. Their
entries have modulus $p$. Summing the absolute values with the tensor normalizations
gives Eq.~\eqref{tensor}.

Each Gram multiplier has trace below $100$, and each scalar multiplier is at most
$100$, as checked in the program. For $m\ge271$ upper bounds on the three losses,
divided by $W$, are
\begin{align*}
 a_m&=8(m+1)\,10^6(m+10)^9(1/3)^{m-6},\\
 b_m&=15(m+1)^2\big[10^6(m+10)^6(2/3)^{m-4}
          +10^7(m+16)^{38}(1/4)^{m-60}\big],\\
 e_m&=60(m+2)^3\,10^8(m+8)^{22}(1/5)^{m-36}.
\end{align*}
Here $\binom li\le l^i$. The single terms have insertion degree at most six. The sum
over $l$ of the diagonal weights of $\mathsf C_k x_k \mathsf C_k^{\dagger}$ equals
$\Tr x_k$, where $\mathsf C_k$ is as in Eq.~\eqref{x}. The two gamma weights have
polynomial degrees nine and six with prefactors at most one. The two-insertion pair
terms have at most $5\cdot9$ entries with reflected indices at most four. These
counts, including the original scalar coefficients, fit within the factors $10^6$.
For the first return family there are at most $28\cdot17^2$ entries, with factor
two, reflected indices at most $27$ and $i+j+d\le44$. For the second there are at
most $16\cdot42^2$ entries, with factor three, reflected indices at most $15$ and
$n+n'+d\le26$. The larger exponents in the display allow slack. Each consecutive
ratio is at most $(272/271)^{40}(2/3)<4/5$. Thus the remaining loss is at most
$5(a_{271}+b_{271}+e_{271})W<10^{-9}W$, also checked with integers.

\subsection{Result of the finite calculation}\label{resulttable}
Let $\ell$ denote the total cost in units of $W$, including the $10^{-9}$ tail
allowance, using only Lemma~\ref{poisson}. The basic lower bound is
$(c-\ell)h+(\eta-\ell)v$. To incorporate Lemma~\ref{seplemma}, put
\[
 w_2=\sum_{r\ge10}\omega_{2,r},\qquad w_3=\sum_{r\ge21}\omega_{3,r}.
\]
The improvement to this bound is
\[
 (\tfrac32 w_2+\tfrac{11}2w_3)h+(\tfrac34w_2+w_3)v.
\]
Indeed the weighted sums in Eq.~\eqref{load} are bounded by their full positive
Poisson averages, so the refined estimates apply even though only finite initial
segments were used.

The last two rows below prove Eqs.~\eqref{directest}
and~\eqref{abstractineq}. All entries are rounded outwards. The comparisons are made
before rounding. The individual costs include the single terms, intermediate
degrees, weights and $10^{-14}$ diagonal allowances.
\begin{center}\small
\begin{tabular}{@{}lrr@{}}
\toprule
Quantity & \texttt{two-channel.json} & \texttt{square.json}\\
\midrule
Remaining constant $c$ & $>.02477835$ & $>.13948125$\\
Singles and intermediate degrees & $<.00053092$ & $<.00002221$\\
Pair cost & $<.00633583$ & $<.00054337$\\
Triple cost & $<.00585268$ & $<.00777924$\\
Total cost $\ell$, including tail & $<.01271943$ & $<.00834482$\\
\midrule
Basic coefficient of $h$ & $>.01205893$ & $>.13113644$\\
Basic coefficient of $v$ & $>.03228057$ & $>.07165518$\\
Saving on $h$ & $>.00351017$ & $>.00230224$\\
Saving on $v$ & $>.00124299$ & $>.00047045$\\
\midrule
Final coefficient of $h$ & $>.01556911$ & $>.13343868$\\
Final coefficient of $v$ & $>.03352357$ & $>.07212564$\\
\bottomrule
\end{tabular}
\end{center}

\section{A five-fermion example}\label{fivefermion}

For a pair $i,j$ among five particles, let $U_{ij}=(z_i-z_j)/2$
and let $V_{ij}$ be the mean of $z_i,z_j$ minus the mean of the
other three coordinates. Multiply the five-particle Vandermonde
by the symmetric polynomial
\[
 \sum_{i<j}
 \left[\prod_{r\ne i,j}(z_i-z_r)(z_j-z_r)\right]
 (V_{ij}^2+U_{ij}^2)^6(V_{ij}^2\pm325U_{ij}^2).
\]
Extracting particles $3,4,5$ in their relative Vandermonde state
amounts, up to normalization, to dividing out their Vandermonde
and setting their coordinates equal. Only the term $i=1,j=2$
survives. Both its bracket and the cross terms in the Vandermonde
supply a factor $(V_{12}^2-U_{12}^2)^3$. With $u=\sqrt2 U_{12}$
and $w=\sqrt{6/5}\,V_{12}$ the resulting amplitudes are
proportional to
\[
 f_\pm(u,w)=u(w^4-9u^4/25)^6(w^2\pm195u^2).
\]
The substitution $u\mapsto iu$ rotates the two spectators about
their COM at fixed $w$ and fixed overall COM. Since
$f_+(iu,w)=i f_-(u,w)$, the joint occupation weights of $u,w$
agree.

Set $d=(z_4-z_5)/\sqrt2$ and $b=(z_4+z_5-2z_3)/\sqrt6$.
The normalized internal state is $\chi=(3db^2-d^3)/\sqrt{24}$.
The even permutation $P=(14)(25)$ interchanges $d,u$ and
reflects $b,w$ as in Eq.~\eqref{blockreflection} with $p=2/3$.
Since the $d$-degree in $\chi$ is one or three, only
the terms $uw^{26}\pm195u^3w^{24}$ contribute to the
overlap. Their coefficient ratio in the normalized basis is
$x_\pm=\pm195\sqrt{3!\,24!/26!}=\pm3\sqrt{39}$.
Writing $R^l=R^l_{2/3}$, we obtain from Eq.~\eqref{ref}
\begin{align*}
 \frac{4\leg{\chi f_\pm}{P\chi f_\pm}}{26!}
 &=3R^{28}(2,2)-2\sqrt3\,x_\pm R^{26}(2,0)
   +x_\pm^2R^{24}(0,0)\\
 &=(2/3)^{24}(263\mp650+351).
\end{align*}
The two matrix elements thus have opposite signs, since
$263+351=614<650$.

\bibliographystyle{apsrev4-2}
\bibliography{references}
\end{document}